\documentclass[twocolumn]{aastex702}

\usepackage{graphicx}
\usepackage{xcolor}
\usepackage{float} %
\hypersetup{
    colorlinks=true,
    linkcolor=blue,
    citecolor=blue,
    urlcolor=blue,
    filecolor=blue
}

\shorttitle{Extended Emission of CEERS Little Red Dots}
\shortauthors{X. Zhao et al.}

\begin{document}

\title{Multi-band Extended Emission in CEERS Little Red Dots}

\author[orcid=0009-0000-1183-2994]{Xiaohan Zhao}
\affiliation{School of Physics, Wuhan University, Wuhan 430072, China}
\email{xiaohanzhao@whu.edu.cn}

\author[orcid=0000-0002-0786-7307]{Xuheng Ding}
\affiliation{School of Physics, Wuhan University, Wuhan 430072, China}
\email{dingxh@whu.edu.cn}

\author[orcid=0009-0006-8707-023X]{Yiyang Zhang}
\affiliation{School of Physics, Wuhan University, Wuhan 430072, China}
\email{}

\author[orcid=0000-0003-4569-2285]{A. J. Battisti}
\affiliation{International Centre for Radio Astronomy Research, University of Western Australia, 7 Fairway, Crawley, WA 6009, Australia}
\affiliation{Research School of Astronomy and Astrophysics, Australian National University, Cotter Road, Weston Creek, ACT 2611, Australia}
\email{andrew.battisti@uwa.edu.au}

\author[orcid=0009-0003-4721-177X]{Chang-Hao Chen}
\affiliation{Kavli Institute for Astronomy and Astrophysics, Peking University, Beijing 100871, People's Republic of China}
\affiliation{Department of Astronomy, School of Physics, Peking University, Beijing 100871, People's Republic of China}
\email{cchen_louis@stu.pku.edu.cn}

\author[orcid=0000-0002-1803-794X]{Isa G. Cox}
\affiliation{Laboratory for Multiwavelength Astrophysics, School of Physics and Astronomy, Rochester Institute of Technology, 84 Lomb Memorial Drive, Rochester, NY 14623, USA}
\email{igc5972@rit.edu}

\author[orcid=0000-0002-9382-9832]{Andreas Faisst}
\affiliation{IPAC, California Institute of Technology, 1200 E. California Blvd., Pasadena, CA 91125, USA}
\email{afaisst@caltech.edu}

\author[orcid=0000-0002-0236-919X]{Ghassem Gozaliasl}
\affiliation{Department of Computer Science, Aalto University, PO Box 15400, FI-00076 Espoo, Finland}
\affiliation{Department of Physics, University of Helsinki, PO Box 64, FI-00014 Helsinki, Finland}
\email{ghassem.gozaliasl@helsinki.fi}

\author[orcid=0000-0001-6947-5846]{Luis C. Ho}
\affiliation{Kavli Institute for Astronomy and Astrophysics, Peking University, Beijing 100871, People's Republic of China}
\affiliation{Department of Astronomy, School of Physics, Peking University, Beijing 100871, People's Republic of China}
\email{lho.pku@gmail.com}

\author[orcid=0000-0002-8412-7951]{Shuowen Jin}
\affiliation{Universit\'e Paris-Saclay, CNRS, Institut d'Astrophysique Spatiale, 91405 Orsay, France}
\email{shuowen.jin@gmail.com}

\author[orcid=0000-0001-9187-3605]{Jeyhan Kartaltepe}
\affiliation{Laboratory for Multiwavelength Astrophysics, School of Physics and Astronomy, Rochester Institute of Technology, 84 Lomb Memorial Drive, Rochester, NY 14623, USA}
\email{jeyhan@astro.rit.edu}

\author[orcid=0000-0002-4359-5994]{Kai Liao}
\affiliation{School of Physics, Wuhan University, Wuhan 430072, China}
\email{liaokai@whu.edu.cn}

\author[orcid=0000-0001-7634-1547]{Zi-Jian Li}
\affiliation{School of Physics, Wuhan University, Wuhan 430072, China}
\email{zjli@nao.cas.cn}

\author[orcid=0009-0003-4742-7060]{Takumi S. Tanaka}
\affiliation{Kavli Institute for the Physics and Mathematics of the Universe (WPI), The University of Tokyo Institutes for Advanced Study, The University of Tokyo, Kashiwa, Chiba 277-8583, Japan}
\affiliation{Department of Astronomy, Graduate School of Science, The University of Tokyo, 7-3-1 Hongo, Bunkyo-ku, Tokyo 113-0033, Japan}
\affiliation{Center for Data-Driven Discovery, Kavli IPMU (WPI), UTIAS, The University of Tokyo, Kashiwa, Chiba 277-8583, Japan}
\email{takumi.tanaka@ipmu.jp}

\author[orcid=0000-0002-8231-063X]{Bei You}
\affiliation{School of Physics, Wuhan University, Wuhan 430072, China}
\email{youbei@whu.edu.cn}

\begin{abstract}
Little Red Dots (LRDs) may represent an early phase of black hole growth, with inferred black hole masses often exceeding expectations from local black hole--stellar mass relations. However, the stellar emission from their host galaxies remains poorly constrained. In this work, we investigate extended emission around 46 LRDs in the CEERS field using JWST/NIRCam imaging in six bands from F115W to F444W. 
We stack the residual images after subtracting the best-fit point sources and measure the extended-component photometry through two-dimensional image decomposition.
The stacked residuals reveal extended emission in all six bands, with annular signal-to-noise ratios of approximately $4$--$15$ and the strongest detection in F356W. The stacked extended-to-total flux ratio decreases monotonically from 0.57 in F115W to 0.26 in F444W. Fitting the stacked extended-component photometry at an adopted redshift of $z=6.11$ with a galaxy model yields $\log_{10}(M_\ast/M_\odot)=8.76^{+0.13}_{-0.19}$ and $A_V=0.53^{+0.25}_{-0.22}$. The galaxy model provides a better fit to the six-band photometry than the tested pure-nebular models constructed using the mean point-source spectral energy distribution (SED) of the CEERS LRDs, with a total $\chi^2$ of 0.7 compared with 14.65--17.95 for the pure-nebular models. 
Our results favor a substantial contribution from stellar populations in the host galaxies of LRDs, although photoionized gas may also contribute to the extended emission.
\end{abstract}


\section{Introduction}
\label{sec:intro}

James Webb Space Telescope (JWST) surveys have identified a population of compact sources at $z\gtrsim4$ with blue rest-frame ultraviolet continua and steeply rising rest-frame optical continua. Their ultraviolet-to-optical spectral energy distributions (SEDs) commonly exhibit a characteristic V-shaped turnover near the Balmer limit \citep{Greene2024,Kocevski2025}, while the sources are unresolved or only marginally resolved in rest-frame optical NIRCam imaging \citep{PerezGonzalez2024,Akins2025}. These objects are commonly referred to as ``Little Red Dots'' (LRDs) \citep{Matthee2024,Kocevski2025,Akins2025,Setton2025}. Many spectroscopically observed LRDs also exhibit broad Balmer emission lines, providing evidence that accreting black holes contribute to the emission of at least part of the population \citep{Kocevski2023,Matthee2024,Kocevski2025}. Their abundance \citep{Akins2025} and unusual combination of photometric, morphological, and spectroscopic properties make LRDs important probes of early black-hole and galaxy growth.

The physical origin of the LRD emission nevertheless remains uncertain. Their broad Balmer emission lines suggest the presence of active galactic nuclei (AGNs), consistent with their compact rest-frame optical morphologies. However, their weak X-ray emission differs from the properties of conventional unobscured AGNs. In particular, stacked X-ray measurements lie below the $L_{\rm X}$--$L_{\mathrm{H}\alpha}$ relation of typical unobscured AGNs, and the deficit is difficult to explain through absorption alone \citep{Yue2024}. Their weak radio and infrared emission, together with limited photometric variability, further distinguishes many LRDs from conventional AGNs \citep{Akins2025,KokuboHarikane2025}. Recent analyses of high-quality JWST spectra further suggest that the broad Balmer-line wings may be produced predominantly by electron scattering in extremely dense ionized gas rather than solely by virial motion. In this interpretation, the central black hole is embedded in a compact ionized cocoon that reprocesses a substantial fraction of its radiation \citep{Rusakov2026}. A related interpretation is the black hole star (BH*) scenario, in which an accreting black hole embedded in a dense gaseous envelope produces the compact red emission, while the surrounding host galaxy may contribute substantially to the observed ultraviolet emission \citep{Naidu2026BHStar,Sun2026BHStar}. Recent spectroscopic studies also indicate that LRDs are heterogeneous, with the relative contributions of black-hole accretion, nebular emission, and young stars varying across the population \citep{PerezGonzalez2026}.

An emerging picture is that many LRDs consist of a compact red core embedded within a more extended component. Evidence for extended emission has been obtained through individual-source decompositions, multi-band morphology measurements, and stacking analyses \citep{Killi2024,Zhang2026LRDHost,Cloonan2026}. Using a sample of 217 LRDs from COSMOS-Web, \citet{Zhang2026LRDHost} detected faint extended emission around LRDs through NIRCam stacking and found that the extended-to-total flux ratio decreases toward longer wavelengths, suggesting an increasingly dominant compact component in the rest-frame optical. Their analysis provided extended-component measurements in four NIRCam bands and inferred a low-mass stellar host under a galaxy-SED interpretation. Rest-frame ultraviolet morphology measurements likewise indicate that some LRDs contain spatially resolved blue emission \citep{Cloonan2026}. More recent spatially resolved spectroscopy has also associated the compact red continuum and broad Balmer emission with the central region, while bluer continuum and narrow-line emission extend to larger scales \citep{Ishikawa2026}. Extended gaseous environments around LRDs are further supported by detections of asymmetric or spatially offset Ly$\alpha$ emission \citep{Ji2026}. The extended broadband emission may arise from stellar continuum in a host galaxy, nebular continuum and strong emission lines from ionized gas, or a combination of both \citep{Chen2025Nebular,Zhang2026LRDHost}. This distinction is particularly important for NIRCam photometry, where rest-frame optical emission lines can contribute substantially to individual filters. Although extended emission has been identified in individual LRDs, its measurement across the broader population remains challenging because of the faint extended component and the dominant compact emission. Stacking provides increased sensitivity to the average extended emission, enabling its wavelength dependence and broadband SED to be characterized at the population level.

In this work, we investigate extended emission around LRDs in the Cosmic Evolution Early Release Science Survey (CEERS) field using JWST/NIRCam imaging from F115W to F444W. Compared with COSMOS-Web, CEERS provides deeper NIRCam imaging and broader six-band wavelength coverage, offering complementary constraints on the extended-component photometry and its broadband SED. We apply uniform selection criteria to a literature-based LRD sample and construct empirical point-spread-function (PSF) libraries for each filter and NIRCam pointing. Point-source fitting and residual stacking are used to detect extended emission in the averaged LRD sample, while S\'ersic fitting of the stacked images is used to measure its six-band photometry. Simulations are used to quantify the associated photometric and structural uncertainties. Finally, we compare the extended-component photometry with a galaxy model including stellar and nebular emission and a pure-nebular model to investigate its physical origin.

Throughout this work, we adopt a flat $\Lambda$CDM cosmology with $H_0=67.4~\mathrm{km\,s^{-1}\,Mpc^{-1}}$ and $\Omega_{\rm m}=0.315$ \citep{Planck2020}. At redshift $z=6.11$, this corresponds to a proper angular scale of $1^{\prime\prime}=5.78~\mathrm{kpc}$. Section~\ref{sec:data_psf} describes the CEERS imaging, sample selection, and empirical PSF libraries. Section~\ref{sec:detection} presents the detection of extended emission and the measurement of its multi-band photometry. Section~\ref{sec:uncertainty} presents the image simulations and uncertainty estimates. Section~\ref{sec:sed} compares the galaxy and pure-nebular models with the observed photometry. Section~\ref{sec:discussion} discusses the physical origin, implications of the extended component, and limitations of this work. Section~\ref{sec:conclusions} summarizes the main conclusions.

\section{Data and sample selection}
\label{sec:data_psf}

\subsection{CEERS imaging and parent LRD sample}
\label{subsec:lrd_sample}

\begin{figure*}[t]
    \centering
    \includegraphics[width=0.98\textwidth]{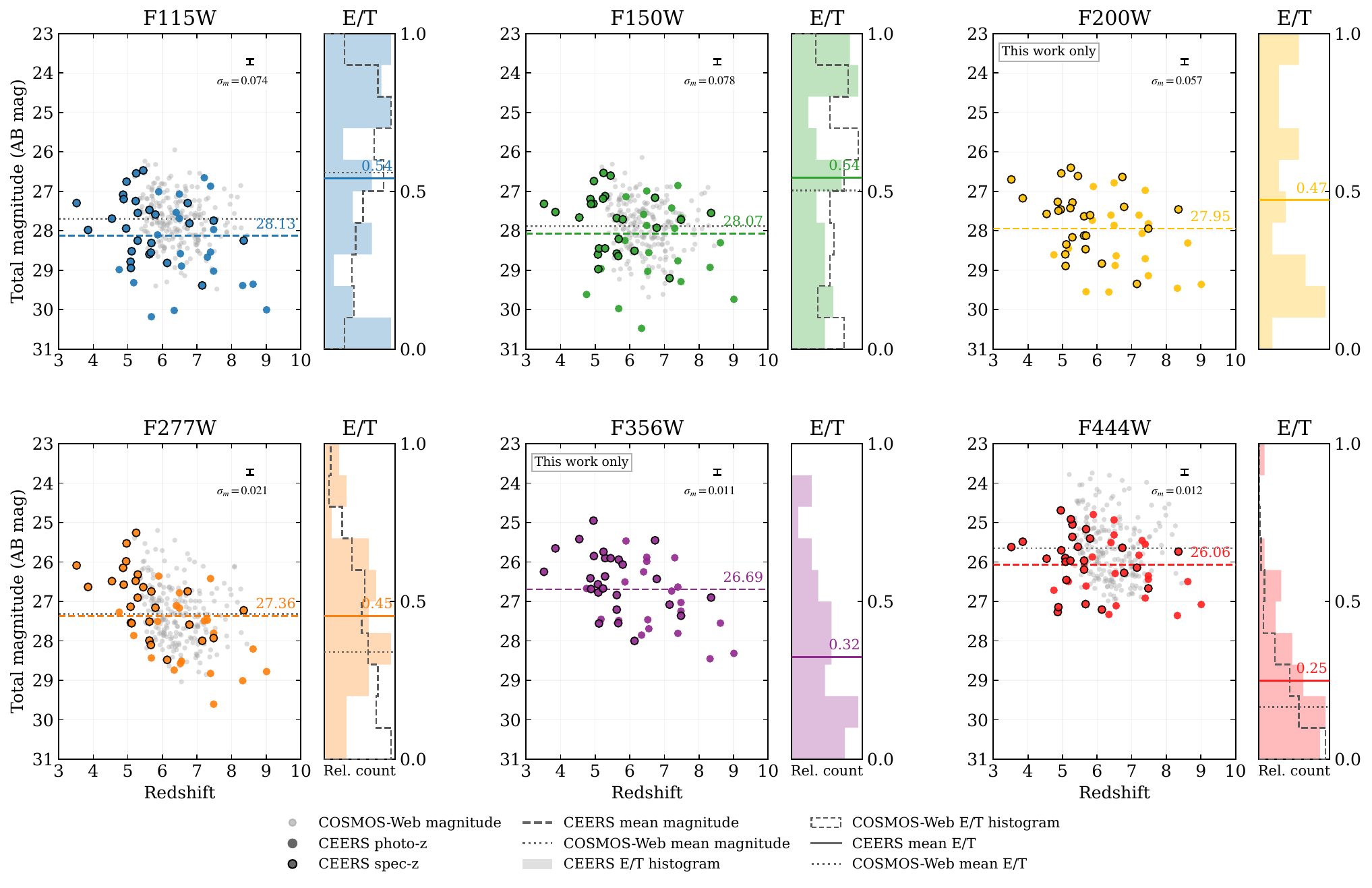}

    \caption{
    Comparison of the 46 CEERS LRDs with the 217 UV-selected COSMOS-Web LRDs of \citet{Zhang2026LRDHost}. For each filter, the left panel shows the redshift--total magnitude distribution, with colored circles representing CEERS LRDs and gray circles representing COSMOS-Web LRDs. CEERS sources with spectroscopic redshifts are marked with black outlines. The dashed colored and dotted gray lines indicate the mean total magnitudes of the CEERS and COSMOS-Web samples, respectively. The representative error bar in each redshift--magnitude panel indicates the median formal total-magnitude uncertainty estimated from the flux covariance matrices of the individual PS+S\'ersic fits, with the morphological parameters held fixed. The right panel shows the distribution of the extended-to-total flux ratio (E/T) derived from individual-object PS+S\'ersic decompositions, with each histogram normalized to its maximum bin count. Colored filled histograms and solid horizontal lines represent the CEERS distributions and their mean values, while gray dashed-outline histograms and dotted horizontal lines represent the corresponding COSMOS-Web measurements. F200W and F356W contain CEERS measurements only.
    }

    \label{fig:sample}
\end{figure*}

We use publicly released JWST/NIRCam imaging from CEERS Data Release 1.0 (DR1.0; JWST ERS Program 1345, PI: S. L. Finkelstein) \citep{Bagley2023CEERS,Finkelstein2025CEERS}.\footnote{\url{https://ceers.github.io/dr1.html}} The mosaics are available in six broad-band filters (F115W, F150W, F200W, F277W, F356W, and F444W) covering all 10 CEERS pointings. Because the NIRCam PSF varies spatially across the CEERS footprint, we treat the pointings separately when constructing the empirical PSFs. For each filter, the candidate PSFs for an LRD are constructed from stars within the same CEERS pointing, as described in Section~\ref{subsec:psf}.

We initially compiled 101 LRD candidate entries located in the CEERS field from recent JWST studies \citep{Kocevski2023,Barro2024,Matthee2024,Kocevski2025,Yue2024,Brooks2024,Taylor2024}, which employed various photometric and/or spectroscopic selection criteria. Cross-matching their R.A. and Dec. yields 74 unique sources.

Following \citet{Zhang2026LRDHost}, we require $F115W-F150W<0.8$ to select LRDs with prominent rest-frame ultraviolet excess.
We further require $C_{444}\geq0.5$, where $C_{444}$ is defined as the ratio of the background-subtracted F444W flux measured within circular apertures of $0.2^{\prime\prime}$ and $0.5^{\prime\prime}$ diameter,
$C_{444}\equiv F_{444}(0.2^{\prime\prime})/F_{444}(0.5^{\prime\prime})$. This criterion follows the compactness selection of \citet{Akins2025} and removes sources with relatively extended or contaminated F444W morphologies.

For each of the 55 LRDs passing these photometric and morphological selections, we extract image cutouts from the corresponding CEERS mosaics. The cutout sizes are $31\times31$ pixels ($0.93^{\prime\prime}\times0.93^{\prime\prime}$) for the three short-wavelength bands (F115W, F150W, and F200W) and $51\times51$ pixels ($1.53^{\prime\prime}\times1.53^{\prime\prime}$) for the three long-wavelength bands (F277W, F356W, and F444W). Neighboring sources are identified using the source-detection procedure in \texttt{galight}, with a nominal detection threshold of $2.8\sigma$ and a minimum detection area of 15 pixels.

\subsection{Empirical PSF construction and final sample selection}
\label{subsec:psf}

Accurate characterization of the NIRCam PSF is essential for separating the compact central emission from faint extended emission. For each filter and CEERS pointing, we identify candidate stars using the \texttt{find\_PSF} routine in \texttt{galight} and visually select three to six isolated, unsaturated stars to construct empirical PSFs.

We fit each LRD in the corresponding filter and pointing with a point-source model using each candidate PSF. We rank the candidate PSFs by the mean reduced $\chi^2$ across these LRDs and inspect the residual images for systematic structures. The PSF with the lowest mean reduced $\chi^2$ is adopted for the corresponding filter at that pointing.
The adopted PSF is used consistently for all LRDs within the corresponding filter and pointing in both the point-source-only (PS-only) and point-source$+$S\'ersic (PS+S\'ersic) fits.

The 54 adopted PSFs are constructed from 31 distinct candidate stars. To further verify their stellar nature, we cross-match these sources with Gaia DR3 \citep{Gaia2023DR3}, the CEERS stellar candidate catalog of \citet{Holwerda2024}, and our parent LRD catalog. Of these, 27 have catalog-based support for their stellar nature, including 10 with significant Gaia proper motions. None matches our parent LRD candidates or the AEGIS-XD X-ray source catalog. The available NIRCam photometry of the remaining four sources shows no obvious LRD-like red continuum.

As a robustness test, we construct a global PSF library for each filter by combining all candidate PSFs across the CEERS NIRCam pointings. For each LRD, we then select the three PSFs from this global library that yield the lowest reduced $\chi^2$ values in the point-source fits.
We repeat the fitting separately with each of these three alternative PSFs and compare the resulting residual morphology and inferred extended-component measurements with those obtained using the adopted local PSF. The main results remain consistent across the tested PSFs. In F444W, the extended-component magnitude varies by only 0.015 mag across the three tested PSFs.

To further refine our LRD sample based on morphology, we impose an additional selection criterion on the quality of the image fits. Using the adopted PSFs, we require both the PS-only and PS+S\'ersic fits to yield $\chi^2_{\nu}\leq2$ in all six NIRCam bands. This criterion favors compact LRDs whose light distributions can be adequately described by a point-source model, reducing the influence of sources with prominent extended or complex structures on the stacking analysis. After coordinate-based deduplication and the color, compactness, and fit-quality selections, the final sample contains 46 unique LRDs. The number of sources remaining after each selection step is summarized in Table~\ref{tab:sample_selection}. Of these, 26 have spectroscopic redshifts, including 25 with confirmed broad Balmer emission. We adopt spectroscopic redshifts where available and photometric redshifts otherwise. The sample has a mean redshift of $z=6.11$. The catalog of the final sample is provided in Appendix~\ref{app:catalog}.

\begin{table}[htbp]
\centering
\caption{Sample selection of CEERS LRDs.}
\label{tab:sample_selection}
\begin{tabular}{lc}
\hline\hline
Selection & Number \\
\hline
Initial compilation & 101 \\
Coordinate-based deduplication & 74 \\
$F115W-F150W<0.8$ & 64 \\
$C_{444}\geq0.5$ & 55 \\
Fit-quality selection & 46 \\
\hline
\end{tabular}
\end{table}

With the final sample defined, we compare the redshift and observed-magnitude distributions of the 46 CEERS LRDs with those of the 217 UV-selected COSMOS-Web LRDs analyzed by \citet{Zhang2026LRDHost}. Figure~\ref{fig:sample} presents the redshift--total magnitude distributions of the two samples, distinguishing CEERS sources with spectroscopic redshifts from those with photometric redshifts. The two samples occupy overlapping ranges in redshift and apparent magnitude, with the COSMOS-Web sample having brighter mean total magnitudes in all four common NIRCam bands.

\section{Image analysis}
\label{sec:detection}

\subsection{Detection of extended emission}
\label{subsec:extended_detection}

\begin{figure*}[t]
    \centering
    \includegraphics[width=0.96\textwidth]{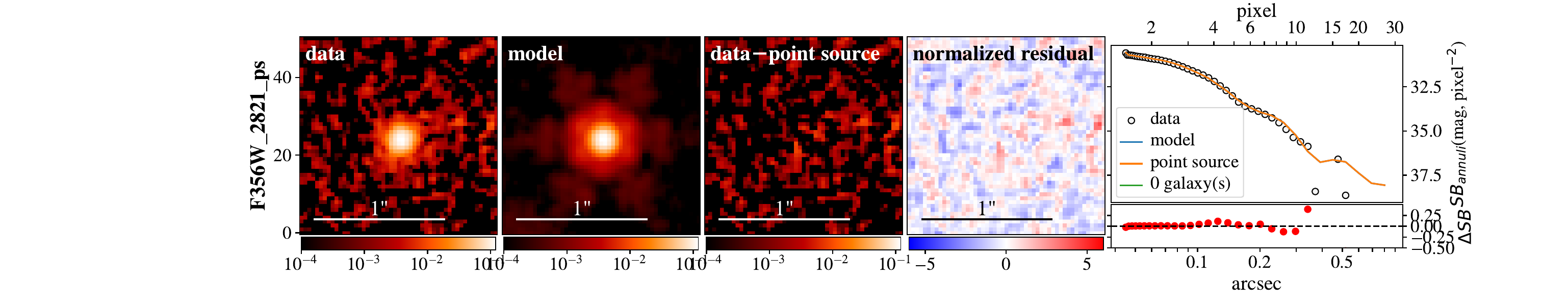}

    \includegraphics[width=0.96\textwidth]{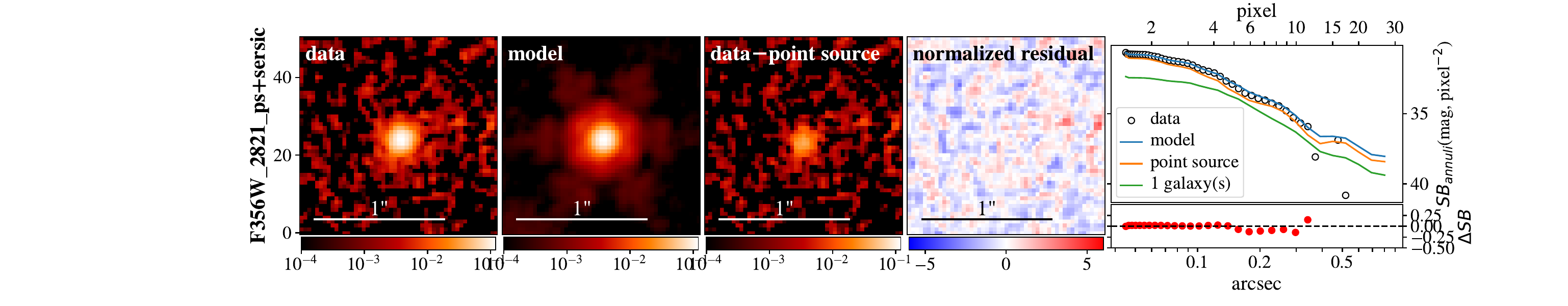}

    \caption{Representative example of image fitting for an individual LRD in F356W. The upper row shows the PS-only fit, and the lower row shows the PS+S\'ersic decomposition of the same source. In each row, the panels show the observed image, the best-fit model, the image after point-source subtraction, the normalized residual image, and the corresponding azimuthally averaged surface-brightness profiles measured in concentric annuli.}

    \label{fig:individual}
\end{figure*}

We perform the two-dimensional image fitting using \texttt{galight} package \citep{Ding2020}. In the first stage, each LRD is modeled as a point source represented by the empirical PSF adopted in Section~\ref{subsec:psf}, with its flux and centroid allowed to vary. Nearby sources are modeled simultaneously with additional S\'ersic components, and their modeled light is subtracted from the target image. The resulting PS-only residual images can reveal extended emission beyond the best-fit unresolved central component. Figure~\ref{fig:individual} (upper row) illustrates the PS-only fitting procedure for a representative LRD in F356W.

We align the PS-only residual images using the fitted point-source centroids and construct an unweighted mean stack in each band from the same 46-object sample. Stacking improves the sensitivity to faint residual emission shared by the population and allows us to examine its spatial distribution around the unresolved central component. The sensitivity of the measurements to the brightest extended components is examined in Section~\ref{subsec:individual_decomposition}.

\begin{figure}[t]
    \centering
    \includegraphics[width=0.38\textwidth]{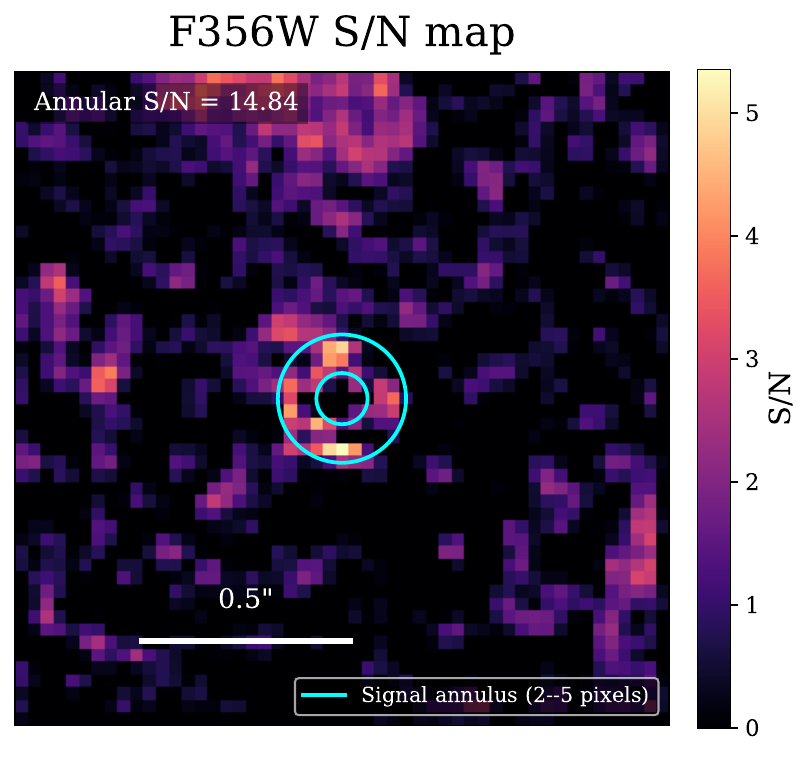}

    \caption{
    S/N map of the stacked PS-only residual in F356W, which provides the strongest non-central residual detection among the six NIRCam bands. The inner pair of circles marks the signal annulus spanning 2--5 pixels ($0.06^{\prime\prime}$--$0.15^{\prime\prime}$), while the outer pair marks the background annulus spanning 10--20 pixels ($0.30^{\prime\prime}$--$0.60^{\prime\prime}$). The positive residual emission extends beyond the unresolved center. The full six-band radial-profile comparison is presented in Appendix~\ref{sec:appendix_profiles} (Figure~\ref{fig:profile}).
    }

    \label{fig:ring}
\end{figure}

We characterize the stacked residuals using two-dimensional signal-to-noise (S/N) maps and azimuthally averaged radial profiles measured in concentric annuli (Figure~\ref{fig:profile} in Appendix~\ref{sec:appendix_profiles}). For each stacked residual image, we estimate the background level and pixel-to-pixel noise from an annulus spanning 10--20 pixels ($0.30^{\prime\prime}$--$0.60^{\prime\prime}$). After $3\sigma$ clipping, the background level ($B$) is taken as the median of the remaining pixels and the background noise ($\sigma_{\rm bkg}$) as their standard deviation. The pixel-level S/N is defined as $({\rm S/N})_i=(R_i-B)/\sigma_{\rm bkg}$, where $R_i$ denotes the flux in pixel $i$ of the stacked PS-only residual image. To quantify the significance of the non-central residual emission, we integrate the background-subtracted residual flux within an annulus spanning 2--5 pixels ($0.06^{\prime\prime}$--$0.15^{\prime\prime}$) and define $({\rm S/N})_{\rm ann}=\sum_i(R_i-B)/(\sigma_{\rm bkg}\sqrt{N_{\rm pix}})$, where the sum runs over the $N_{\rm pix}$ pixels within the annulus. Both the signal and background annuli are indicated in Figure~\ref{fig:ring}. We adopt the same annuli for all six bands. For comparison, we also measure the residual S/N within a circular aperture of radius 5 pixels ($0.15^{\prime\prime}$), using the same noise estimator. These integrated S/N estimates assume independent pixel noise and do not explicitly account for spatially correlated background noise in the NIRCam mosaics.

The stacked residuals show positive non-central emission in all six NIRCam bands. The annular S/N values are 8.13, 5.65, 4.16, 7.83, 14.98, and 5.93 in F115W, F150W, F200W, F277W, F356W, and F444W, respectively. The corresponding aperture S/N values are 8.76, 5.52, 2.96, 6.67, 12.41, and 4.41, indicating that the positive residual emission is not dependent on excluding the central pixels. F356W provides the highest S/N, and its two-dimensional S/N map is shown in Figure~\ref{fig:ring}.

The radial profiles presented in Appendix~\ref{sec:appendix_profiles} show positive residual emission at non-zero radii in all six bands. The residual enhancement is concentrated primarily within the inner $\sim0.15^{\prime\prime}$, consistent with the spatial scale used for the annular S/N measurement. The off-center residual morphology reflects the difference between the observed stacked light distribution and the best-fit unresolved component. Together, these measurements provide evidence for extended emission beyond the unresolved central component in the selected CEERS LRD sample.

To assess the effect of spatially correlated background noise, we perform matched-PSF point-source null tests in F356W and F444W. For each band, we inject pure point sources with the same total magnitudes as the 46 observed LRDs into source-free regions of the corresponding CEERS mosaics, preserving the spatially correlated background noise and including source Poisson noise. Each mock source is fitted with the same empirical PSF used for its generation. The residual images are aligned using the fitted point-source centroids, normalized by their fitted point-source fluxes, and combined using an unweighted mean. We construct 200 mock stacks of 46 sources in each band and apply the same normalization and stacking procedure to the observed LRDs.

The integrated PS-normalized residual fluxes within the $0.06^{\prime\prime}$--$0.15^{\prime\prime}$ annulus are consistent with zero in the mock stacks, with mean values and standard deviations of $-0.0021 \pm 0.0031$ and $-0.0009 \pm 0.0025$ in F356W and F444W, respectively. 
These results indicate that the extended emission detected is unlikely to arise from random noise, including spatially correlated background fluctuations.

\subsection{Photometry of the Extended Emission from Stacked Images}
\label{subsec:host_photometry}

Having detected extended emission through PS-only residual stacking, we now measure its multi-band photometry using individual PS+S\'ersic decompositions and then perform stacking analysis.

For each LRD, we subtract the best-fit point-source component and the modeled neighboring sources from the observed image, retaining the extended emission and residual noise. We combine the resulting images using an unweighted mean in each band. We construct the corresponding effective PSF by aligning and averaging the adopted PSFs of the 46 LRDs.

We fit the stacked point-source-subtracted image in each band with a single S\'ersic component convolved with the corresponding effective PSF. The free parameters are its flux, effective radius $R_{\rm e}$, S\'ersic index $n$, centroid coordinates, and ellipticity parameters $(e_1,e_2)$. The effective radius is restricted to $0.03^{\prime\prime}\leq R_{\rm e}\leq0.10^{\prime\prime}$, the S\'ersic index to $0.5\leq n\leq7$, and the ellipticity parameters to $-0.3\leq e_1,e_2\leq0.3$.

\begin{figure*}[t]
    \centering
    \includegraphics[width=0.98\textwidth]{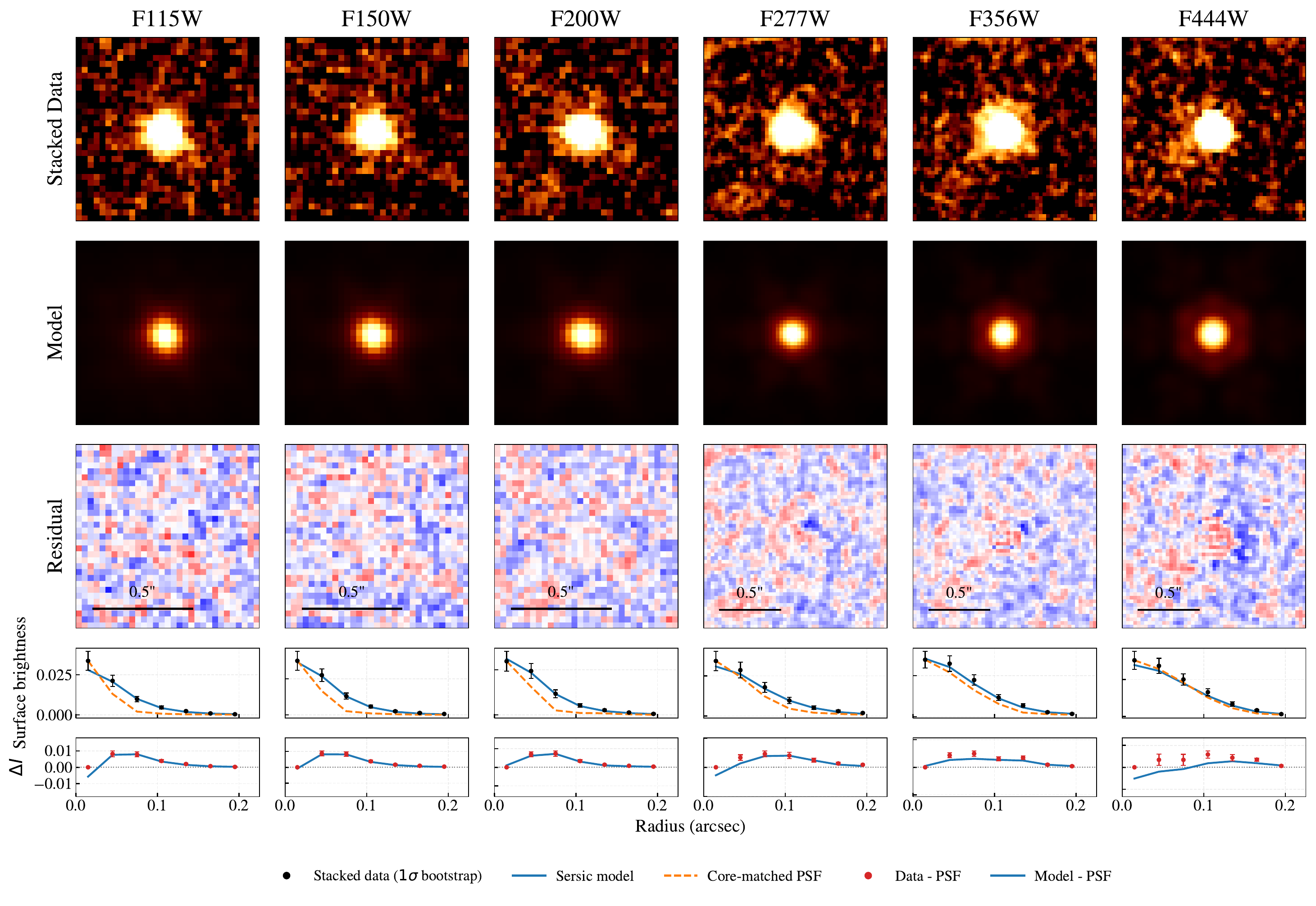}

    \caption{
    Stacked products from the PS+S\'ersic analysis in the six NIRCam bands.
    In each column, from top to bottom, we show the stacked data, the best-fit model, the residual image after model subtraction, the azimuthally averaged radial profiles, and the radial differences relative to the core-matched effective PSF.
    The error bars represent the $1\sigma$ uncertainties estimated from bootstrap resampling.
    The stacked light profiles exhibit excess emission relative to the effective PSFs, with FWHM ratios ranging from 1.12 to 1.65.
    }

    \label{fig:stack}
\end{figure*}

Figure~\ref{fig:stack} presents the stacked fitting results in all six bands. The azimuthally averaged profiles of the stacked PS-subtracted images are broader than the corresponding effective PSFs. We measure the full width at half maximum (FWHM) from the peak-normalized radial profiles. The ratios of the FWHMs of the stacked PS-subtracted images to those of the corresponding effective PSFs are 1.49, 1.65, 1.60, 1.31, 1.25, and 1.12 in F115W, F150W, F200W, F277W, F356W, and F444W, respectively. The relative broadening is more pronounced at shorter wavelengths. The fitted S\'ersic components reproduce the observed profiles and provide the extended-component photometry in each filter.

The directly measured extended-component magnitudes range from 28.75 AB in F200W to 27.75 AB in F444W. The stacked extended-to-total flux ratio decreases monotonically from 0.57 in F115W to 0.26 in F444W, indicating that the extended component contributes a progressively smaller fraction of the observed light toward longer wavelengths, while the unresolved central component becomes increasingly dominant.

The fitted effective radii span approximately 0.17--0.26~kpc at the adopted mean redshift of $z=6.11$. The best-fit S\'ersic index lies at or very close to the lower bound of $n=0.5$ in F200W, F277W, F356W, and F444W, with 68\%, 40\%, 100\%, and 95\% of the corresponding bootstrap realizations reaching or approaching this boundary, respectively. The F444W effective radius is also close to the adopted lower fitting limit. These boundary effects limit the reliability of the structural parameters. We examine the recovery of the photometric and structural parameters with image simulations in Section~\ref{sec:uncertainty}.

\begingroup
\renewcommand{\arraystretch}{1.45}
\begin{deluxetable*}{lccccc}
\tabletypesize{\small}
\tablewidth{\textwidth}
\tablecaption{Summary of the stacked extended-component measurements and mean individual extended-to-total flux ratios in the six NIRCam bands. The uncertainties of the stacked parameters are estimated from the 16th--84th percentile intervals of 300 bootstrap realizations, while those of the mean individual extended-to-total flux ratios are estimated from 3000 bootstrap realizations. The axis ratios are reported as bootstrap medians. Systematic uncertainties are assessed in Section~\ref{sec:uncertainty}.\label{tab:stack_pssersic}}
\tablehead{
\colhead{Filter}
& \colhead{Extended-component magnitude}
& \colhead{$n$}
& \colhead{$R_{\rm e}$ (kpc)}
& \colhead{$q$}
& \colhead{Mean individual E/T}
}
\startdata
F115W
& $\mathstrut 28.64^{+0.20}_{-0.17}$
& $\mathstrut 0.79^{+0.21}_{-0.12}$
& $\mathstrut 0.25^{+0.03}_{-0.02}$
& $\mathstrut 0.78^{+0.09}_{-0.09}$
& $\mathstrut 0.54^{+0.05}_{-0.05}$ \\[3pt]
F150W
& $\mathstrut 28.64^{+0.19}_{-0.15}$
& $\mathstrut 0.76^{+0.24}_{-0.26}$
& $\mathstrut 0.23^{+0.03}_{-0.02}$
& $\mathstrut 0.81^{+0.07}_{-0.09}$
& $\mathstrut 0.54^{+0.05}_{-0.05}$ \\[3pt]
F200W
& $\mathstrut 28.75^{+0.23}_{-0.20}$
& $\mathstrut 0.50$\tablenotemark{a}
& $\mathstrut 0.23^{+0.02}_{-0.02}$
& $\mathstrut 0.81^{+0.09}_{-0.10}$
& $\mathstrut 0.47^{+0.04}_{-0.04}$ \\[3pt]
F277W
& $\mathstrut 28.14^{+0.26}_{-0.22}$
& $\mathstrut 0.50$\tablenotemark{a}
& $\mathstrut 0.22^{+0.02}_{-0.06}$
& $\mathstrut 0.44^{+0.09}_{-0.04}$
& $\mathstrut 0.46^{+0.04}_{-0.04}$ \\[3pt]
F356W
& $\mathstrut 27.94^{+0.17}_{-0.15}$
& $\mathstrut 0.50$\tablenotemark{a}
& $\mathstrut 0.21^{+0.02}_{-0.03}$
& $\mathstrut 0.72^{+0.12}_{-0.13}$
& $\mathstrut 0.31^{+0.04}_{-0.04}$ \\[3pt]
F444W
& $\mathstrut 27.75^{+0.18}_{-0.17}$
& $\mathstrut 0.50$\tablenotemark{a}
& $\mathstrut 0.17^{+0.04}_{-0.00}$
& $\mathstrut 0.69^{+0.13}_{-0.16}$
& $\mathstrut 0.25^{+0.03}_{-0.03}$ \\
\enddata
\tablenotetext{a}{The S\'ersic index reaches or approaches the lower fitting bound of $n=0.5$ and is not reliably constrained.}
\end{deluxetable*}
\endgroup

\subsection{Individual decompositions and extended-to-total flux ratios}
\label{subsec:individual_decomposition}

In addition to the stacked analysis, we perform PS+S\'ersic decompositions of individual LRDs using the same empirical PSFs adopted in the PS-only fits. We adopt the same parameter bounds as in the stacked fits, except that the S\'ersic index is restricted to $1\leq n\leq4$. The S\'ersic centroid is initialized at the target position and allowed to vary during the optimization. Additional sources within the fitting region are represented by separate S\'ersic components. The lower row of Figure~\ref{fig:individual} illustrates the individual PS+S\'ersic decomposition of a representative LRD in F356W. For each LRD, we define the extended-to-total flux ratio (E/T) as the fitted S\'ersic flux divided by the sum of the fitted point-source and S\'ersic fluxes. The mean E/T in each band is calculated by averaging the individual ratios with equal weight assigned to each LRD.

To assess whether an extended component is preferred for individual LRDs, we compare the Bayesian information criterion (BIC) of the two models, defining $\Delta\mathrm{BIC}=\mathrm{BIC}_{\rm PS}-\mathrm{BIC}_{\rm PS+Sersic}$. The PS+S\'ersic model is strongly favored ($\Delta\mathrm{BIC}>10$) for 24--28\% of the sources in F115W--F200W and 46--52\% in F277W--F444W.

\begin{figure*}[t]
    \centering
    \includegraphics[width=0.94\textwidth]{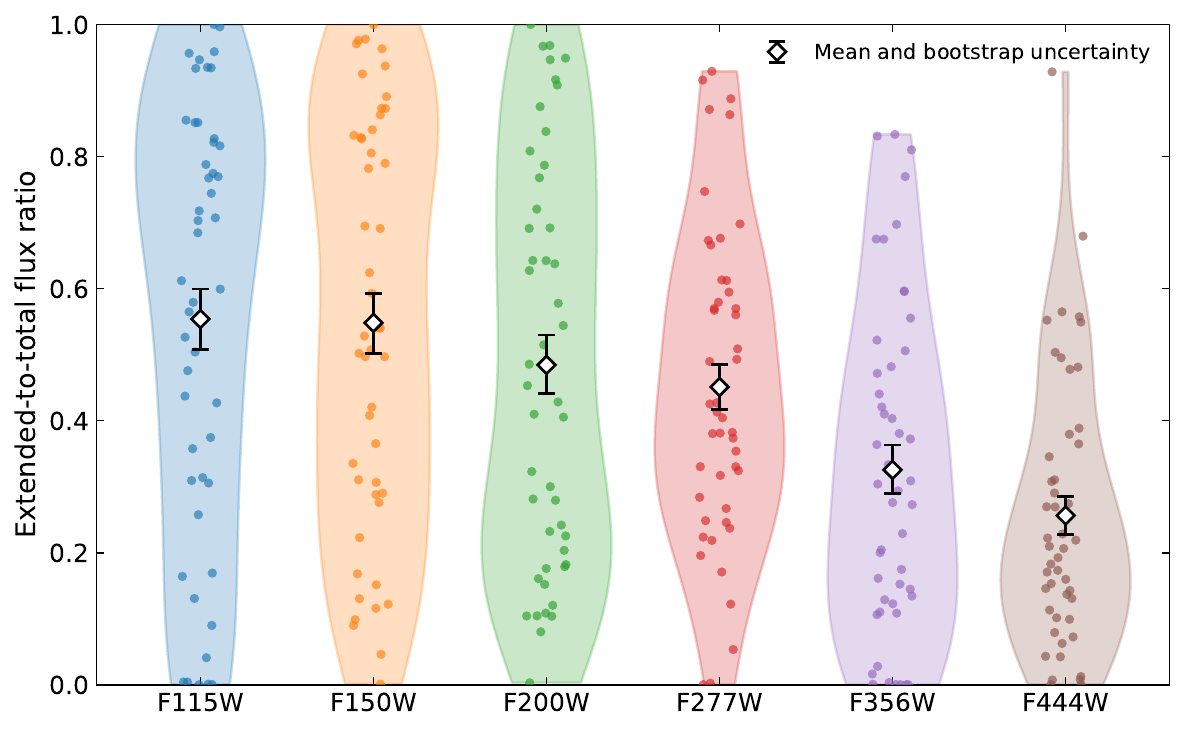}

    \caption{Distributions of the extended-to-total flux ratios derived from individual-object PS+S\'ersic decompositions in the six NIRCam bands. The shaded violins represent the kernel density estimates of the distributions, and the colored circles show the fitted ratios for individual LRDs. The open diamonds mark the mean ratios, with error bars representing the 16th--84th percentile intervals from 3000 bootstrap realizations.}

    \label{fig:flux}
\end{figure*}

Figure~\ref{fig:flux} shows the distributions of the E/T derived from the individual decompositions. The distributions exhibit substantial source-to-source variation in all six bands. At shorter wavelengths, the extended-to-total flux ratios span nearly the entire range from zero to unity, whereas at longer wavelengths the distributions shift toward lower values. The mean individual E/T decreases from 0.54 in F115W to 0.25 in F444W, consistent with the wavelength dependence obtained from the stacked measurements. The stacked extended-component measurements and mean individual E/T values are summarized in Table~\ref{tab:stack_pssersic}.

To assess the influence of the brightest extended components, we exclude the ten LRDs with the brightest extended components in each band and recalculate the mean individual E/T. The mean individual E/T decreases by 0.01--0.07 across the six bands, while preserving its overall wavelength dependence. These results indicate that the wavelength dependence of the mean individual E/T is not solely driven by the brightest extended components.

The structural parameters of the individual decompositions are often poorly constrained because of the faint extended emission and the dominant central PSF. We therefore adopt the stacked decomposition as our baseline measurement of the extended-component photometry and use the injection--recovery simulations in Section~\ref{sec:uncertainty} to calibrate the photometry and quantify its uncertainties for the spectral modeling in Section~\ref{sec:sed}.

\section{Uncertainty estimation from image simulations}
\label{sec:uncertainty}

We inject mock sources into the observed images and recover them using PS+S\'ersic decomposition to quantify the measurement biases and scatter. The simulations are carried out independently in all six NIRCam bands using the same fitting procedures applied to the observed LRDs.

\subsection{Injection--recovery simulations}
\label{subsec:simulation_setup}

For each band, we generate 3000 mock LRD images using the fitted properties of the 46 observed sources as templates, following a similar mock-source construction approach to that adopted by \cite{Zhang2026LRDHost}. For each realization, we randomly select one observed LRD and independently perturb its fitted parameters with uniform random offsets to generate mock sources with properties similar to those of the observed sample. The total magnitude is perturbed within $\pm0.2$ mag, the extended-to-total flux ratio within $\pm0.05$, the effective radius within $\pm0.01^{\prime\prime}$, the S\'ersic index within $\pm0.2$, the axis ratio within $\pm0.02$, the position angle within $\pm0.02$ rad, and each centroid coordinate within $\pm10^{-4}$ arcsec. After perturbation, the input parameters are restricted to $10^{-4}\leq{\rm E/T}\leq0.95$, $0.03^{\prime\prime}\leq R_{\rm e}\leq0.10^{\prime\prime}$, $1\leq n\leq4$, and $0.1\leq q\leq0.999$, where $q$ is the axis ratio. The same bounds on $R_{\rm e}$ and $n$ are used when fitting the simulated and observed individual LRDs.

Each mock LRD consists of a point-source component and an extended S\'ersic component convolved with an empirical PSF. The simulated source is injected into a source-free region of the corresponding CEERS DR1.0 NIRCam mosaic. This procedure preserves the background structure and spatially correlated noise of the observed images, with source Poisson noise added explicitly. We then fit each mock image using the same PS+S\'ersic model as for the observed LRDs.

For the individual-object recovery test, the PSF used to generate each mock source is randomly selected from empirical PSFs, while a separately selected empirical PSF is used for fitting. This allows us to assess the effects of PSF mismatch together with background fluctuations and source Poisson noise. The median offsets in the recovered extended-component magnitudes are $-0.01$, $+0.04$, $+0.12$, $+0.08$, $+0.07$, and $+0.15$ mag in F115W, F150W, F200W, F277W, F356W, and F444W, respectively. The recovered extended-component fluxes are slightly underestimated in all bands except F115W, where the median offset is close to zero. The recovery of the photometric and structural parameters is discussed in Section~\ref{subsec:simulation_recovery}.

We also perform stacked-image recovery tests. For each realization, one mock image is selected for each of the 46 observed-source templates, producing a stack of 46 mock LRDs drawn from the 3000 individual simulations. The mock images are aligned at their centers and combined using an unweighted mean. We generate 200 stacked realizations in each NIRCam band. Each stacked image is fitted with a S\'ersic model using a matched effective PSF constructed by averaging the empirical PSFs used to generate its constituent mock sources.

\subsection{Recovery of extended-component photometry and structural parameters}
\label{subsec:simulation_recovery}

We evaluate the recovery of the extended-component magnitude and effective radius by comparing the fitted parameters with their injected values. The extended-component flux is defined consistently for the injected and recovered models as the difference between the total model flux and the point-source flux.

\begin{figure*}[t]
    \centering
    \includegraphics[width=\textwidth]{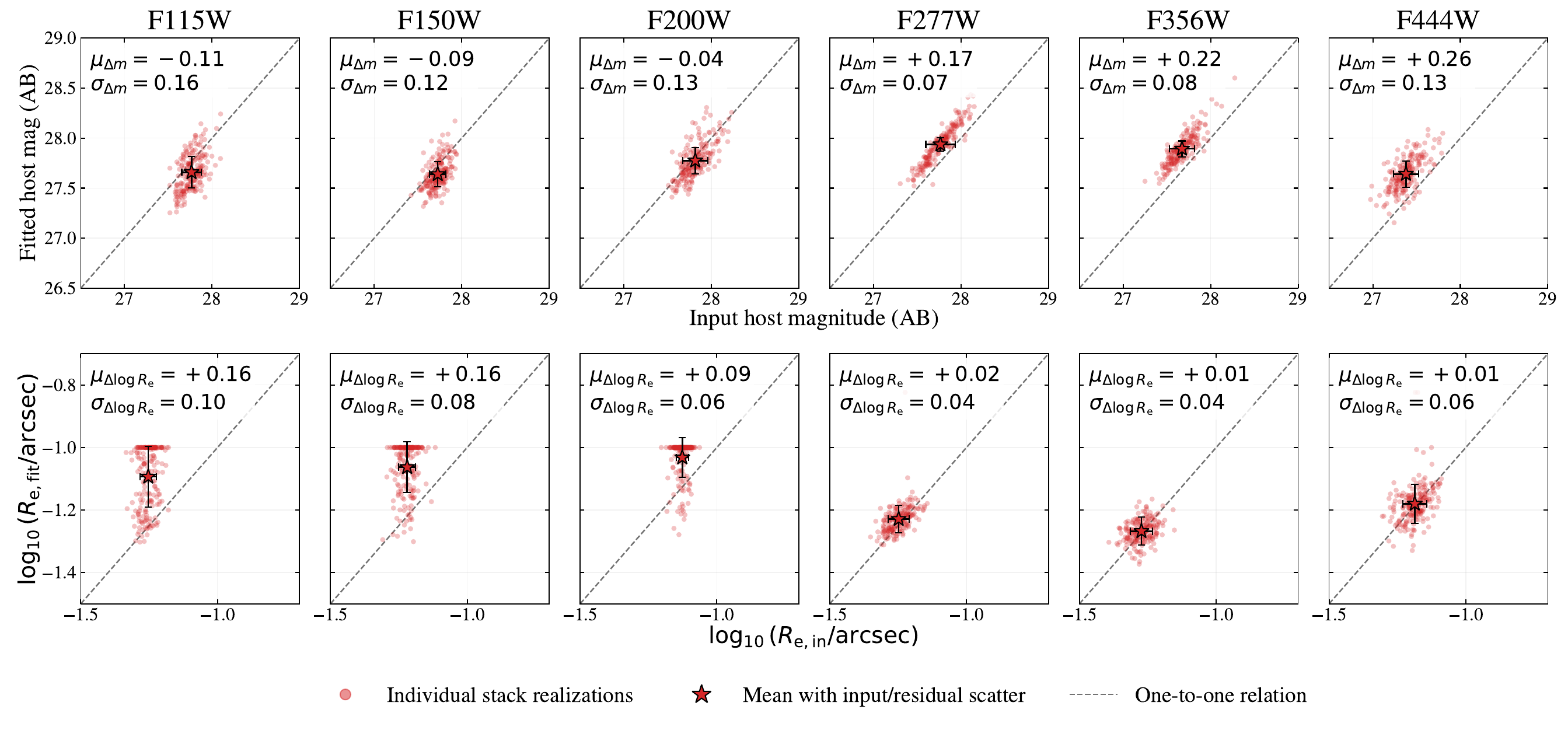}

    \caption{Injection--recovery tests for the extended-component magnitude and effective radius of the stacked LRDs in the six NIRCam bands. The upper panels compare the injected and recovered extended-component magnitudes, and the lower panels show the corresponding comparison for $\log_{10}R_{\rm e}$. Each red point represents one of the 200 stacked realizations, constructed from 46 mock LRDs. The stars mark the mean injected and recovered values, with horizontal error bars representing the standard deviation of the injected values and vertical error bars representing the standard deviation of the recovery residuals. The mean ($\mu$) and standard deviation ($\sigma$) of the recovery residuals are indicated in each panel. The dashed lines indicate the one-to-one relation. The extended-component magnitudes are recovered with relatively small scatter, while the effective radii exhibit systematic overestimation and boundary effects in the shorter-wavelength bands.}

    \label{fig:simulation}
\end{figure*}

Figure~\ref{fig:simulation} compares the injected and recovered extended-component magnitudes and effective radii for the 200 stacked realizations in each of the six NIRCam bands. We define the recovery offsets as $\Delta m=m_{\rm rec}-m_{\rm inj}$ and $\Delta\log_{10}R_{\rm e}=\log_{10}(R_{\rm e,rec}/R_{\rm e,inj})$. We quantify the photometric bias and scatter using the median and standard deviation of $\Delta m$, respectively.

The stacked-image simulations reveal band-dependent offsets in the recovered extended-component photometry. The median offsets are $-0.15$, $-0.09$, $-0.06$, $+0.18$, $+0.22$, and $+0.27$ mag in F115W, F150W, F200W, F277W, F356W, and F444W, respectively, with standard deviations of 0.16, 0.12, 0.13, 0.07, 0.08, and 0.13 mag. The extended-component fluxes are systematically overestimated in the three shorter-wavelength bands and underestimated in the three longer-wavelength bands.

The recovery of the effective radii exhibits a stronger wavelength dependence. The mean offsets in $\log_{10}R_{\rm e}$ are $+0.16$, $+0.16$, $+0.09$, $+0.02$, $+0.01$, and $+0.01$ dex across the six bands. In F115W and F150W, the recovered effective radii are systematically overestimated, with many realizations reaching the upper fitting bound. The recovery improves toward longer wavelengths. These results motivate our emphasis on the integrated extended-component photometry rather than the detailed structural parameters. The individual-object recovery tests similarly show that the extended-component photometry is better constrained than the detailed structural parameters.

A heterogeneous stack combines sources with different intrinsic surface-brightness profiles and does not have a uniquely defined intrinsic S\'ersic effective radius. We therefore use the stacked-radius recovery test to characterize the behavior of the fitting procedure.

Overall, the simulations show more reliable recovery of extended-component photometry than of structural parameters, with measurable photometric biases across the six bands. We use the median stacked recovery offsets to calibrate the observed extended-component magnitudes and include the residual recovery scatter in the final uncertainty estimates described below.

\subsection{Final photometric uncertainties}
\label{subsec:photometric_uncertainty}

We combine the recovery scatter from the injection--recovery simulations with the finite-sample uncertainty estimated through bootstrap resampling. The simulations quantify measurement biases and scatter for sources with known input properties, while the bootstrap characterizes the variation in the stacked photometry arising from the finite observed sample.

We perform image-level bootstrap resampling \citep{Efron1979} by drawing 46 objects with replacement from the final sample in each band. The resampled images are aligned, mean-stacked, and refitted with the PS+S\'ersic model. We repeat this procedure 300 times to obtain the bootstrap distributions of the extended-component photometry and structural parameters.

The measured stacked extended-component magnitude is corrected using the median recovery offset from the stacked-image simulations. With $\Delta m=m_{\rm rec}-m_{\rm inj}$, the corrected magnitude is defined as $m_{\rm corr}=m_{\rm obs}-{\rm median}(\Delta m)$. We subtract the median from the recovery-offset distribution to obtain the residual recovery scatter.

We propagate the bootstrap uncertainty and residual recovery scatter through $2\times10^{5}$ Monte Carlo realizations. In each realization, we draw a value from the bootstrap photometric distribution and add a random offset from the centered recovery-offset distribution. The 16th and 84th percentiles of the resulting distribution define the final asymmetric uncertainties of the bias-corrected extended-component photometry. These measurements are used for the SED modeling in Section~\ref{sec:sed}.

For the SED fitting, we symmetrize the photometric uncertainties by averaging their lower and upper values and impose a minimum fractional uncertainty of 5\%.

\section{Spectral modeling of the stacked extended emission}
\label{sec:sed}

We use the bias-corrected six-band extended-component photometry derived in Section~\ref{subsec:photometric_uncertainty} to investigate the physical origin of the extended emission. We consider two models: a galaxy model containing stellar continuum and nebular emission associated with star formation, and a pure-nebular model describing gas photoionized by the compact central source.

We fit the stacked extended-component photometry in the six JWST/NIRCam bands with \texttt{bagpipes} \citep{Carnall2018}, fixing the redshift to $z=6.11$, approximately the mean redshift of the sample. We adopt the Bruzual \& Charlot stellar-population synthesis models \citep{BruzualCharlot2003} with a Kroupa \& Boily initial mass function \citep{KroupaBoily2002}. The star-formation history is represented by an exponentially declining model. The stellar-population age is allowed to vary from 0.005 Gyr to 0.98 times the age of the Universe at the adopted redshift, and the exponential timescale is allowed to vary over $0.03\leq\tau\leq3.0$ Gyr. Uniform priors are adopted over $6\leq\log_{10}(M_{\rm formed}/M_\odot)\leq12$ and $0.1\leq Z/Z_\odot\leq1.5$. Dust attenuation is described by the Calzetti law \citep{Calzetti2000}, with $0\leq A_V\leq4$ mag. Nebular line and continuum emission associated with the stellar population are included with the ionization parameter fixed at $\log_{10}U=-2.5$, and the gas-phase metallicity is tied to the stellar metallicity.

The photometric uncertainties are those derived in Section~\ref{subsec:photometric_uncertainty}. We adopt the mean of the lower and upper uncertainties for each band and impose a minimum fractional uncertainty of 5\%. The posterior distributions are sampled with the \texttt{Nautilus} nested sampler.

At $z=6.11$, the inferred parameters are $\log_{10}(M_\ast/M_\odot)=8.76^{+0.13}_{-0.19}$, $A_V=0.53^{+0.25}_{-0.22}$, and $\mathrm{SFR}=1.42^{+0.84}_{-0.44}\,M_\odot\,\mathrm{yr}^{-1}$. The mass-weighted stellar age is $0.28^{+0.14}_{-0.16}$ Gyr. The reported SFR is averaged over the most recent 100 Myr. The parameter uncertainties are conditional on the adopted redshift and do not include redshift uncertainties.

The galaxy model reproduces the six-band photometry with a minimum total $\chi^2$ of 0.70. The inferred stellar mass, dust attenuation, star-formation rate, and mass-weighted stellar age characterize the stacked extended emission under the adopted galaxy model and mean-redshift approximation.

To test the pure-nebular interpretation discussed by \citet{Chen2025Nebular} and \citet{Zhang2026LRDHost}, we generate photoionization models using \texttt{Cloudy} C23.01 \citep{Chatzikos2023Cloudy,Gunasekera2023Cloudy}. We adopt the mean point-source SED of the 46 CEERS LRDs as the incident continuum, convert it to rest-frame luminosity densities at $z=6.11$, and interpolate it in logarithmic wavelength--luminosity-density space using a shape-preserving cubic interpolator. Shortward of the rest-frame wavelength of F115W, we extrapolate the continuum with $L_\nu\propto\lambda^{-0.166}$ down to 100~\AA, with an alternative prescription extending to 10~\AA.

The models assume an open geometry with a covering factor of unity, an inner radius of 1~pc, and spatially constant hydrogen number density and metallicity. Following \citet{Chen2025Nebular}, we adopt a maximum outer radius of 1.7~kpc. The calculations stop when the electron temperature falls below $10^3$~K or the maximum radius is reached. The model grid spans $\log_{10}(n_{\rm H}/\mathrm{cm}^{-3})=2,3,4$ and $Z=0.0001,0.0004,0.004$. We extract the outward diffuse emission from the \texttt{DiffOut} component, including nebular continuum and emission lines, and allow its overall normalization to vary.

\begin{figure*}[t]
    \centering
    \includegraphics[width=0.86\textwidth]{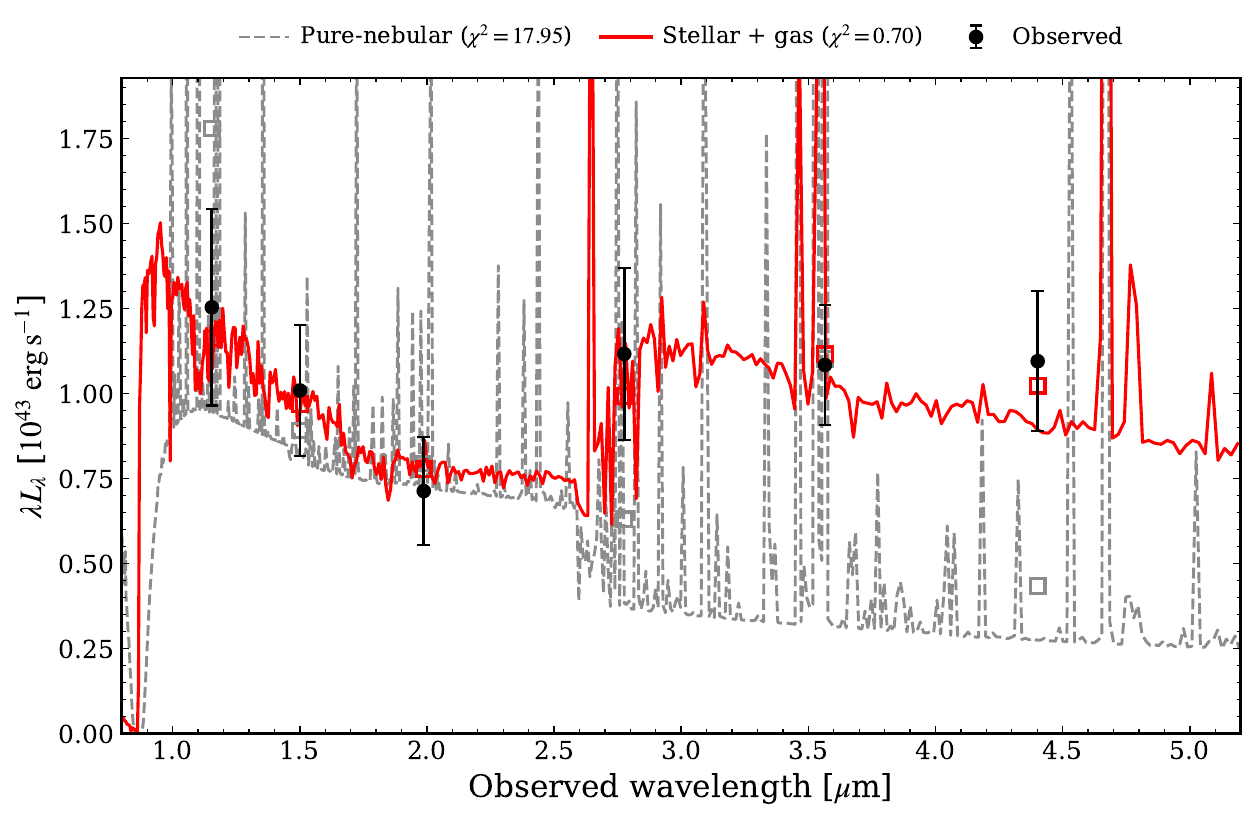}

    \caption{
    Comparison of the galaxy and pure-nebular models fitted to the bias-corrected stacked extended-component photometry. Black circles show the calibrated measurements with uncertainties derived from bootstrap resampling and injection--recovery simulations. The red curve shows the maximum-likelihood galaxy spectrum based on stellar populations with associated nebular emission ($\chi^2=0.70$), and the red open squares mark its predicted NIRCam photometry. The gray dashed curve shows the best-fitting pure-nebular spectrum generated using the mean point-source SED of the CEERS LRDs as the incident radiation field, extrapolated down to 10~\AA, with a fixed hydrogen number density of $10^4~\mathrm{cm}^{-3}$ ($\chi^2=17.95$). The gray open squares mark its predicted NIRCam photometry.
    }

    \label{fig:sed_comparison}
\end{figure*}

The best-fitting pure-nebular models yield minimum total $\chi^2$ values of 14.65 and 17.95 for the 100~\AA\ and 10~\AA\ extrapolations, respectively. The 100~\AA\ solution reaches the upper density boundary, while the 10~\AA\ model is evaluated at fixed $\log_{10}(n_{\rm H}/\mathrm{cm}^{-3})=4$ because lower-density models fail the \texttt{Cloudy} energy-conservation check. Both models provide substantially poorer fits than the galaxy model ($\chi^2=0.70$). In particular, the 10~\AA\ model underpredicts the F277W and F444W photometry (Figure~\ref{fig:sed_comparison}), favoring a substantial stellar contribution to the extended emission.

\section{Discussion}
\label{sec:discussion}

\subsection{Physical origin of the extended emission}
\label{subsec:discussion_detection}

The broad distributions of individual extended-to-total flux ratios suggest that the relative contribution of extended emission may vary substantially among LRDs. These measurements are consistent with a population containing compact central sources surrounded by extended components of varying prominence.

The six-band extended-component photometry favors a galaxy model containing stellar continuum and associated nebular emission over the tested pure-nebular models. Spatially extended narrow-line emission has also been identified in individual LRDs and can arise from gas photoionized by the compact central source \citep{Chen2025Nebular}. These results suggest that stars contribute substantially to the extended emission, while gas photoionized by the compact central source may provide an additional contribution.

Medium-band imaging available in the CEERS field, together with spatially resolved spectroscopy, offers further opportunities to separate the stellar continuum, nebular continuum, and emission-line contributions to the extended emission.

\subsection{Comparison with previous studies of LRD extended emission}
\label{subsec:discussion_comparison}

Our results are broadly consistent with the COSMOS-Web stacking analysis of \citet{Zhang2026LRDHost}. Both studies recover extended emission with a decreasing extended-to-total flux ratio toward longer wavelengths. The inferred stellar masses are also comparable, with $\log_{10}(M_\ast/M_\odot)=8.76$ in CEERS and $\simeq9.02$ in COSMOS-Web.

The directly measured extended-component magnitudes of our CEERS sample are brighter than those of COSMOS-Web by 0.27, 0.59, and 0.62 mag in F115W, F150W, and F277W, respectively, while the F444W magnitudes are nearly identical (27.75 and 27.71 AB). The F444W stacked extended-to-total flux ratios, however, differ substantially, at approximately 26\% and 11.8\%, respectively. This difference is associated with a larger relative contribution from the unresolved central component in the COSMOS-Web stack. Figure~\ref{fig:psfex_photometry} presents a comparison of the rest-frame extended-component luminosities obtained from the CEERS empirical-PSF and PSFEx measurements and the published COSMOS-Web photometry.

As shown in Figure~\ref{fig:sample}, the two samples have overlapping redshift and apparent-magnitude distributions, but the COSMOS-Web sample is brighter on average by 0.44, 0.18, 0.05, and 0.42 mag in F115W, F150W, F277W, and F444W, respectively. The COSMOS-Web sample also exhibits lower mean individual extended-to-total flux ratios in the three longer-wavelength bands shared by the two surveys. In particular, the COSMOS-Web sample applies an additional red-color criterion of F277W-F444W$>1.5$, resulting in differences in the color distributions of the selected populations. The individual E/T ratios as a function of F277W-F444W color for both samples are shown in Appendix~\ref{app:et_color} (Figure~\ref{fig:et_color}). To assess the effect of this selection criterion, we apply the same color cut to our CEERS sample, retaining 19 of the 46 LRDs. The stacked PS-only residuals become weaker in F115W--F200W, while positive residuals persist in F277W--F444W. The mean individual extended-to-total flux ratios retain a similar wavelength dependence. The stacked extended-component magnitudes become 0.27--0.52 mag fainter in F115W--F356W and 0.28 mag brighter in F444W. These results suggest that the color selection affects the measured extended-component photometry, although the reduced sample size also increases the measurement uncertainty. CEERS provides deeper individual NIRCam imaging, particularly in the shorter-wavelength bands, which may improve the sensitivity to faint extended emission. Conversely, the shallower imaging of COSMOS-Web may preferentially select LRDs with brighter compact components, resulting in lower extended-to-total flux ratios even when their extended-component luminosities are comparable to those of the CEERS sample. Differences in sample selection, observational depth, and morphological decomposition may therefore jointly contribute to the observed discrepancies.

The common wavelength dependence is consistent with recent spatially resolved observations of LRDs. Blue or rest-frame ultraviolet emission can be more extended than the red continuum, while narrow-line and Ly$\alpha$ emission may extend beyond the compact central source \citep{Cloonan2026,Ishikawa2026,Ji2026}. Together, these results support a picture of compact red central sources accompanied by bluer extended stellar and gaseous components.

\subsection{PSF mismatch}
\label{subsec:limitations}

The main systematic uncertainty in the morphological analysis arises from PSF mismatch. Small differences between the true and adopted PSFs can affect the residual structures and the PS+S\'ersic decompositions, particularly on spatial scales close to the NIRCam resolution limit. We assess this effect using empirical PSFs constructed separately for each filter and CEERS pointing, alternative PSF selections across the CEERS field, and injection--recovery simulations.

As an additional consistency check, we repeat the PS+S\'ersic decompositions using locally constructed PSFEx models for all 46 LRDs. The individual fitting quality is similar between the two PSF approaches across all six bands (Figure~\ref{fig:psfex_chisq}). The stacked extended-component magnitudes differ by less than 0.22 mag in five bands, with a larger difference of 0.51 mag in F356W (Table~\ref{tab:psfex_stack}; Figure~\ref{fig:psfex_photometry}). The mean individual extended-to-total flux ratios exhibit a similar wavelength dependence, decreasing overall from 0.54 to 0.25 for the empirical PSFs and from 0.51 to 0.26 for the PSFEx models. These results support the overall consistency of the extended-component measurements across the two PSF modeling approaches.

The effective PSF in a broad-band filter depends on the spectral shape of the observed source because the monochromatic PSF varies with wavelength. \citet{BonaqueGonzalez2026} showed that chromatic PSF mismatch between LRDs and stellar templates can systematically transfer nuclear light into the fitted S\'ersic component, potentially leading to an overestimation of the extended emission. In a recent response to this work, Y. Zhang et al. (2026, submitted) performed injection--recovery experiments using observed point-source-dominated LRDs as empirical templates and found no evidence for a systematic overestimation of the recovered extended-component flux in F444W. 

Following their approach, we select five extremely point-source-dominated LRDs with point-source flux fractions exceeding 93\%. Neither their stacked PS-only residuals nor their stacked images after point-source subtraction from PS+S\'ersic fits show detectable extended emission. Using the observed F444W images of these LRDs as point-source templates, we generate 150 mock images by injecting S\'ersic components with magnitudes of 25.6--30 mag, effective radii of $0.03^{\prime\prime}$--$0.10^{\prime\prime}$, and S\'ersic indices of 1--4. The mock images are fitted using empirical stellar PSFs, thereby retaining the potential mismatch between the observed LRD profiles and the stellar PSFs.

The mean difference between the individually recovered and injected extended-component magnitudes is 0.296 mag, while the stacking analysis yields a systematic offset of 0.015 mag with a scatter of 0.024 mag. Alignment, background subtraction, and other aspects of the stacking procedure may also contribute to the measured offsets. Our experiments similarly show no evidence for a systematic overestimation of the recovered extended-component flux.

\subsection{Redshift mixing and wavelength dependence}
\label{subsec:redshift_mixing}

Stacking LRDs across a broad redshift range combines emission on different physical scales and at different rest-frame wavelengths. Since our images are stacked in the observed angular frame, the effective radius inferred at the sample mean redshift represents a characteristic physical scale of the stacked emission rather than the mean physical effective radius of the individual LRDs. The wavelength mixing also broadens the contributions of individual spectral features to the stacked photometry. \citet{Zhang2026LRDHost} investigated redshift-dependent variations in COSMOS-Web using redshift bins of width $\Delta z=0.5$ and found broadly consistent extended-component magnitudes and sizes across the well-populated bins, with some variation in stellar mass.

\begin{figure*}[t]
    \centering
    \includegraphics[width=0.86\textwidth]{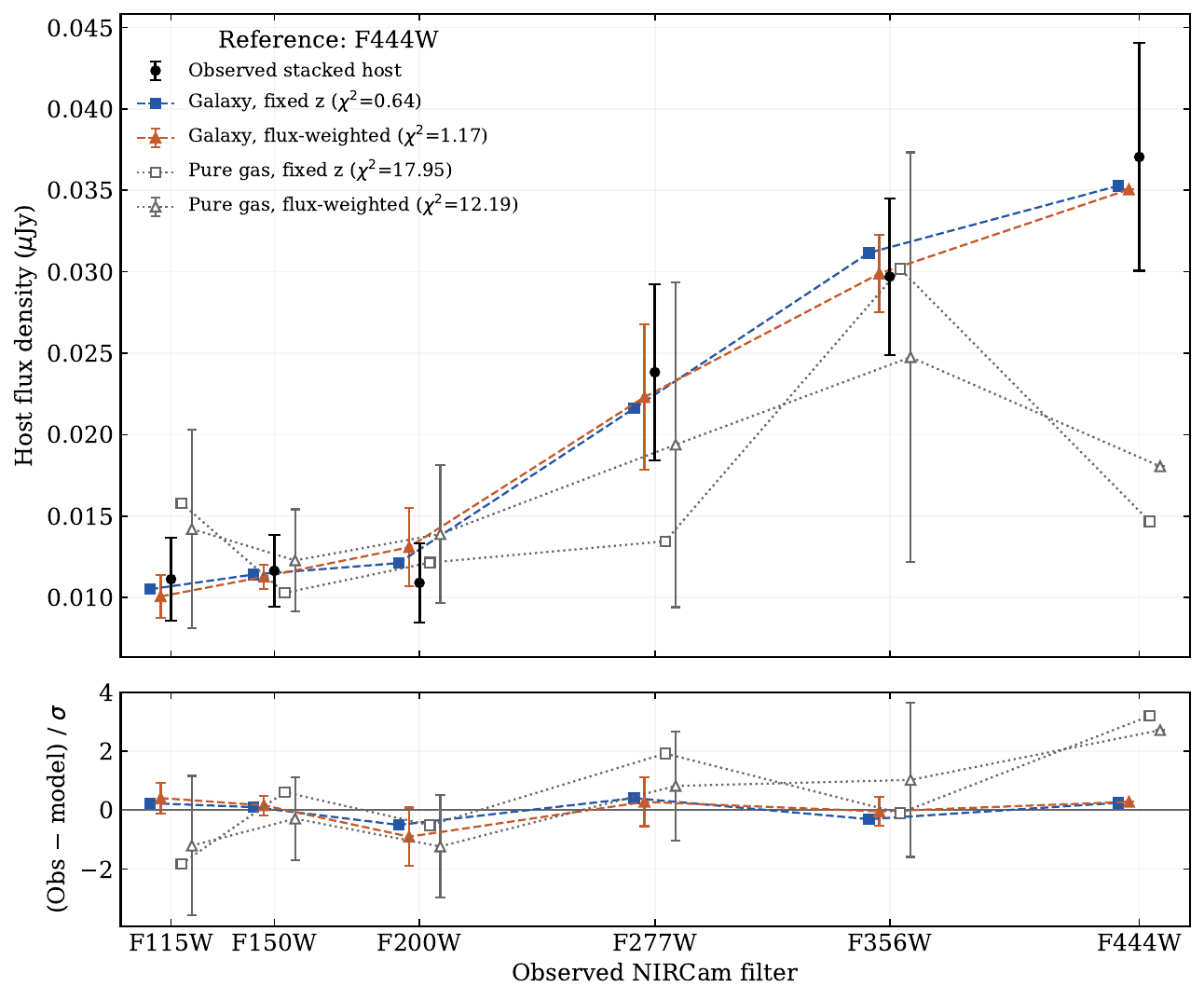}

    \caption{Effect of the sample redshift distribution on the SED modeling of the stacked extended emission. Black circles show the bias-corrected stacked photometry and its uncertainties. Blue squares represent the galaxy model at the mean redshift ($z=6.11$), while orange triangles show the average photometry obtained by placing the same spectral template at the individual redshifts of the 46 LRDs. Gray open squares and triangles show the corresponding pure-nebular models. The averages are weighted by the individual F444W extended fluxes, with error bars indicating the weighted standard deviations after normalization. The lower panel shows the residuals normalized by the observational uncertainties. Symbols are slightly offset horizontally for clarity.}

    \label{fig:redshift_mixing}
\end{figure*}

To assess the impact of redshift mixing on our stacked photometry, we manually shift the best-fitting rest-frame galaxy and pure-nebular templates to the individual redshifts of the 46 LRDs. The individual synthetic photometry is normalized to F444W and averaged using the measured individual F444W extended-component fluxes as weights, with a free overall normalization for each combined template. Figure~\ref{fig:redshift_mixing} compares the resulting models with their fixed-redshift counterparts at $z=6.11$. The total $\chi^2$ changes from 0.64 to 1.17 for the galaxy template and decreases from 17.95 to 12.19 for the pure-nebular template. The galaxy model reproduces all six measurements within $1\sigma$ and remains relatively insensitive to redshift mixing, while the pure-nebular model exhibits a stronger dependence on the redshift distribution. These results support the mean-redshift approximation for the adopted galaxy template.

\section{Conclusions}
\label{sec:conclusions}

We investigate the extended emission of a selected sample of 46 compact CEERS LRDs using JWST/NIRCam DR1.0 imaging in six bands from F115W to F444W. We construct empirical PSFs for each filter and CEERS pointing, perform point-source residual stacking, and measure the extended-component photometry through S\'ersic fitting of the stacked images.

The PS-only residual stacks reveal positive non-central emission in all six NIRCam bands, with annular signal-to-noise ratios of 8.13, 5.65, 4.16, 7.83, 14.98, and 5.93 in F115W, F150W, F200W, F277W, F356W, and F444W, respectively. The stacked light profiles also exhibit excess emission relative to the corresponding effective PSFs outside the central region. Together, these results provide evidence for extended emission beyond the unresolved central component in our selected sample of compact LRDs.

The stacked point-source-subtracted image yields extended-to-total flux ratios decreasing from 0.57 in F115W to 0.26 in F444W, indicating an increasing contribution from the compact central component toward longer wavelengths. The individual decompositions exhibit substantial source-to-source variation in their extended-to-total flux ratios, while their mean values show a similar wavelength dependence.

Injection--recovery simulations show that the extended-component photometry is recovered more reliably than the structural parameters, with band-dependent photometric biases. We calibrate the stacked photometry using these simulations and incorporate the recovery scatter and bootstrap uncertainty into the subsequent SED modeling.

At the adopted mean redshift of $z=6.11$, the galaxy model gives
$\log_{10}(M_\ast/M_\odot)=8.76^{+0.13}_{-0.19}$,
$A_V=0.53^{+0.25}_{-0.22}$,
and
$\mathrm{SFR}=1.42^{+0.84}_{-0.44}\,M_\odot\,\mathrm{yr}^{-1}$,
with a mass-weighted stellar age of $0.28^{+0.14}_{-0.16}$ Gyr.
The galaxy model reproduces the six-band photometry with a total $\chi^2$ of 0.70, compared with 14.65--17.95 for the tested pure-nebular models, favoring a substantial stellar contribution to the extended emission.

Our results are broadly consistent with previous COSMOS-Web stacking measurements while extending the characterization of LRD extended emission to six NIRCam bands. Together with recent spatially resolved observations, they support a picture in which a compact red central source is accompanied by a bluer extended component containing stars and potentially spatially extended ionized gas. Deeper multi-band imaging and spatially resolved spectroscopy will enable further characterization of these contributions and their variation across the LRD population.

\begin{acknowledgments}
This work was supported by National Natural Science Foundation of China (Grant No. 12573017). X.D. and K.L. acknowledge the National Key R\&D Program of China (No. 2024YFC2207400).
L.C.H. was supported by the National Science Foundation of China (12233001) and the China Manned Space Program (CMS-CSST-2025-A09).
S.J. acknowledges the UPSaclay STAR $\phi$ program (Grant Agreement ID: 101216532) from the European Union's COFUND action, a part of the Marie Sk\l{}odowska-Curie Actions Program within the European Commission MSCA framework.
B.Y. is supported by the Fundamental Research Funds for the Central Universities; by Xiaomi Foundation/Xiaomi Young Talents Program.
\end{acknowledgments}

\clearpage
\appendix
\raggedbottom %

\section{Radial profiles of the stacked point-source residuals}
\label{sec:appendix_profiles}

\begin{figure}[H]
    \centering

    \begin{minipage}[t]{0.435\textwidth}
        \centering
        \includegraphics[width=\textwidth]{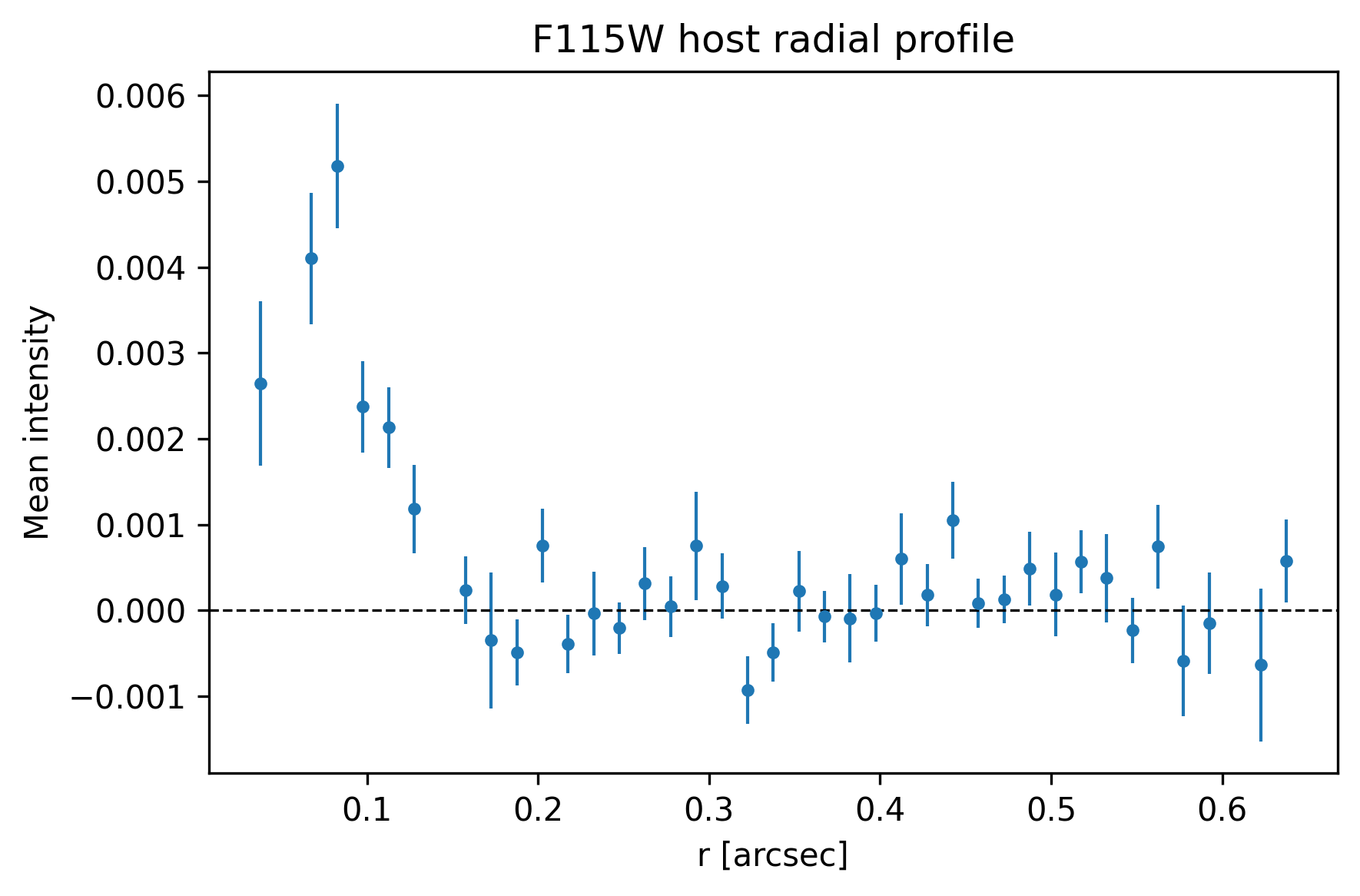}
        \small (a) F115W
    \end{minipage}
    \hfill
    \begin{minipage}[t]{0.435\textwidth}
        \centering
        \includegraphics[width=\textwidth]{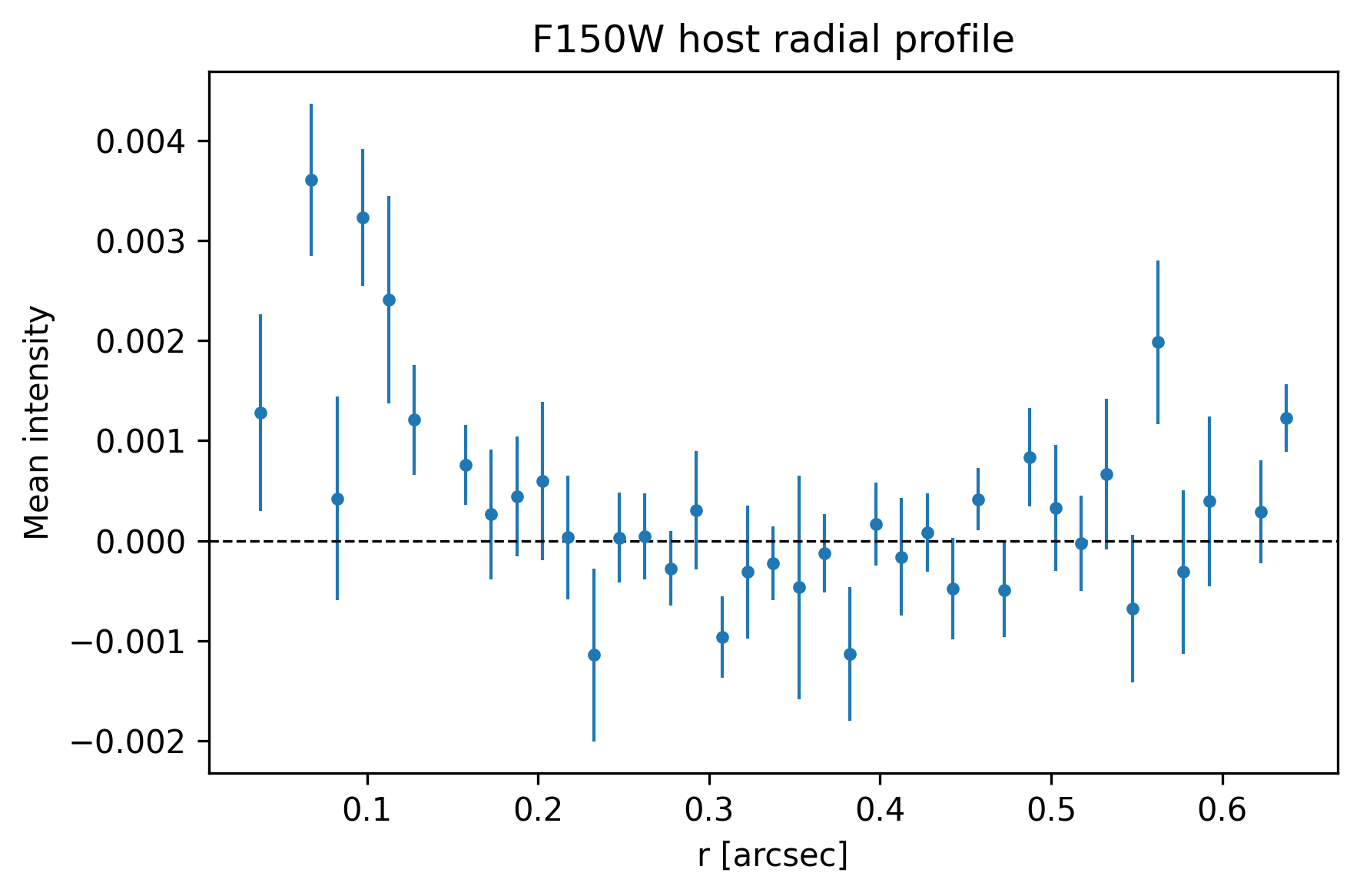}
        \small (b) F150W
    \end{minipage}

    \vspace{0.3em}

    \begin{minipage}[t]{0.435\textwidth}
        \centering
        \includegraphics[width=\textwidth]{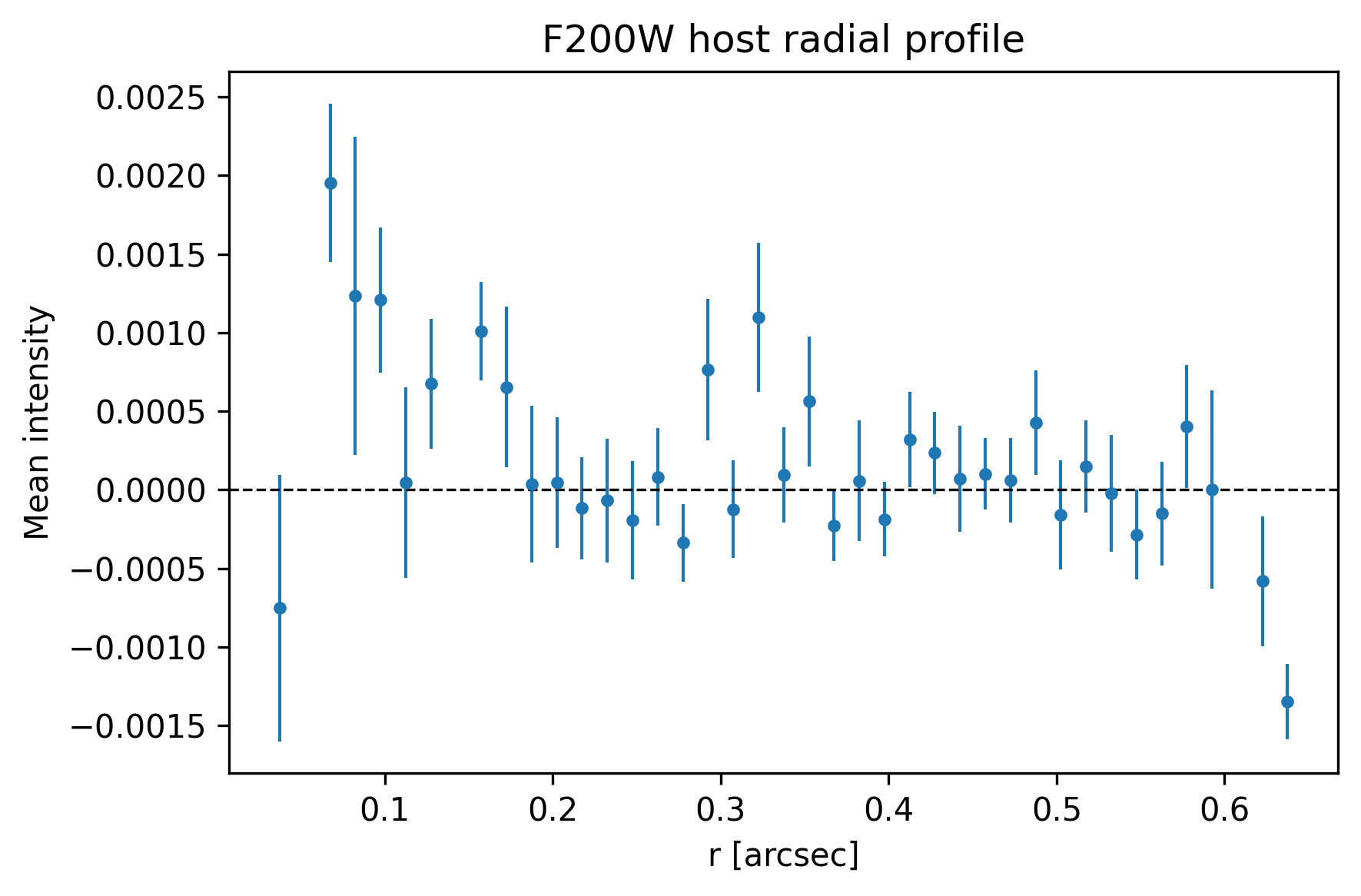}
        \small (c) F200W
    \end{minipage}
    \hfill
    \begin{minipage}[t]{0.435\textwidth}
        \centering
        \includegraphics[width=\textwidth]{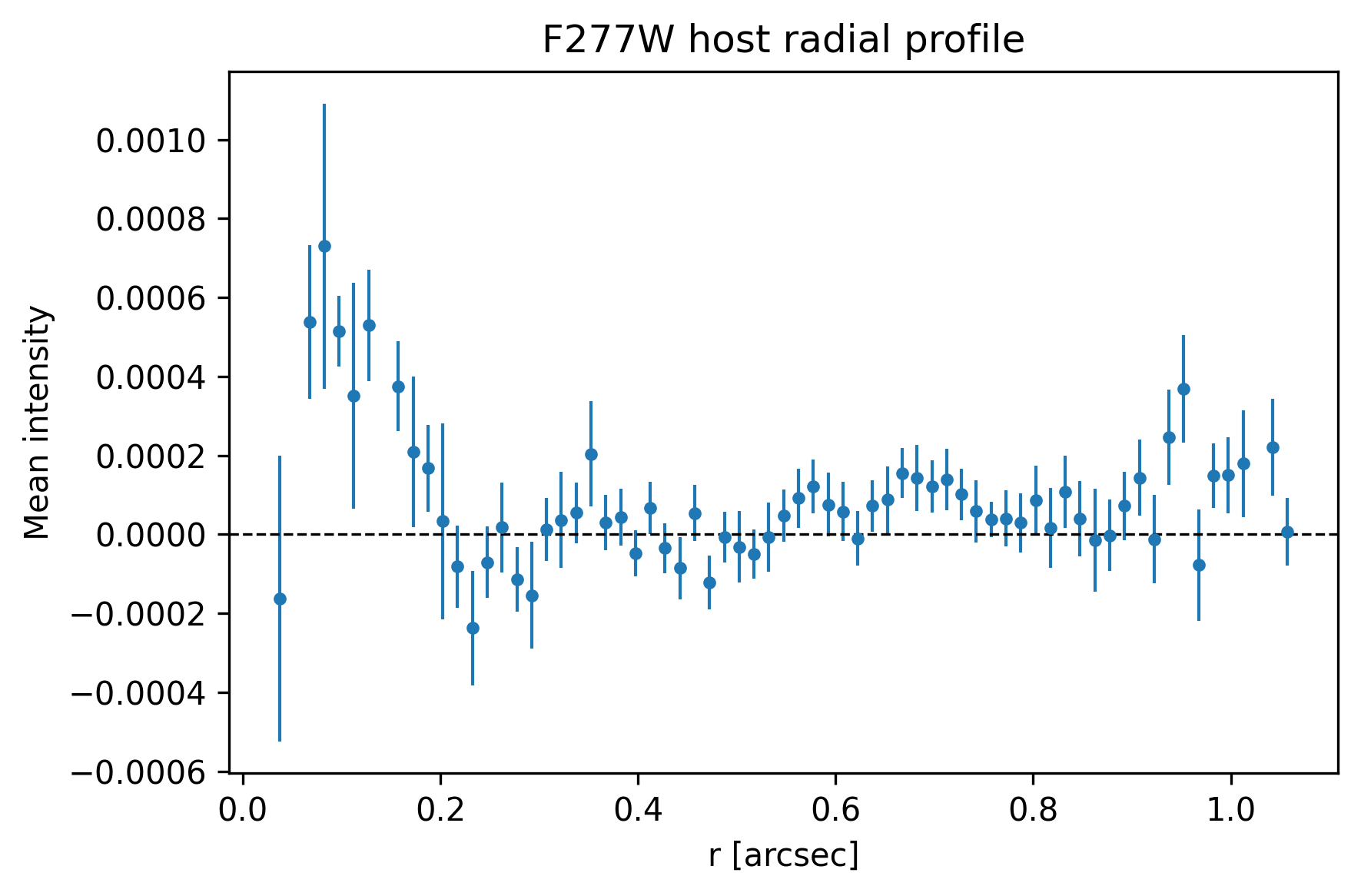}
        \small (d) F277W
    \end{minipage}

    \vspace{0.3em}

    \begin{minipage}[t]{0.435\textwidth}
        \centering
        \includegraphics[width=\textwidth]{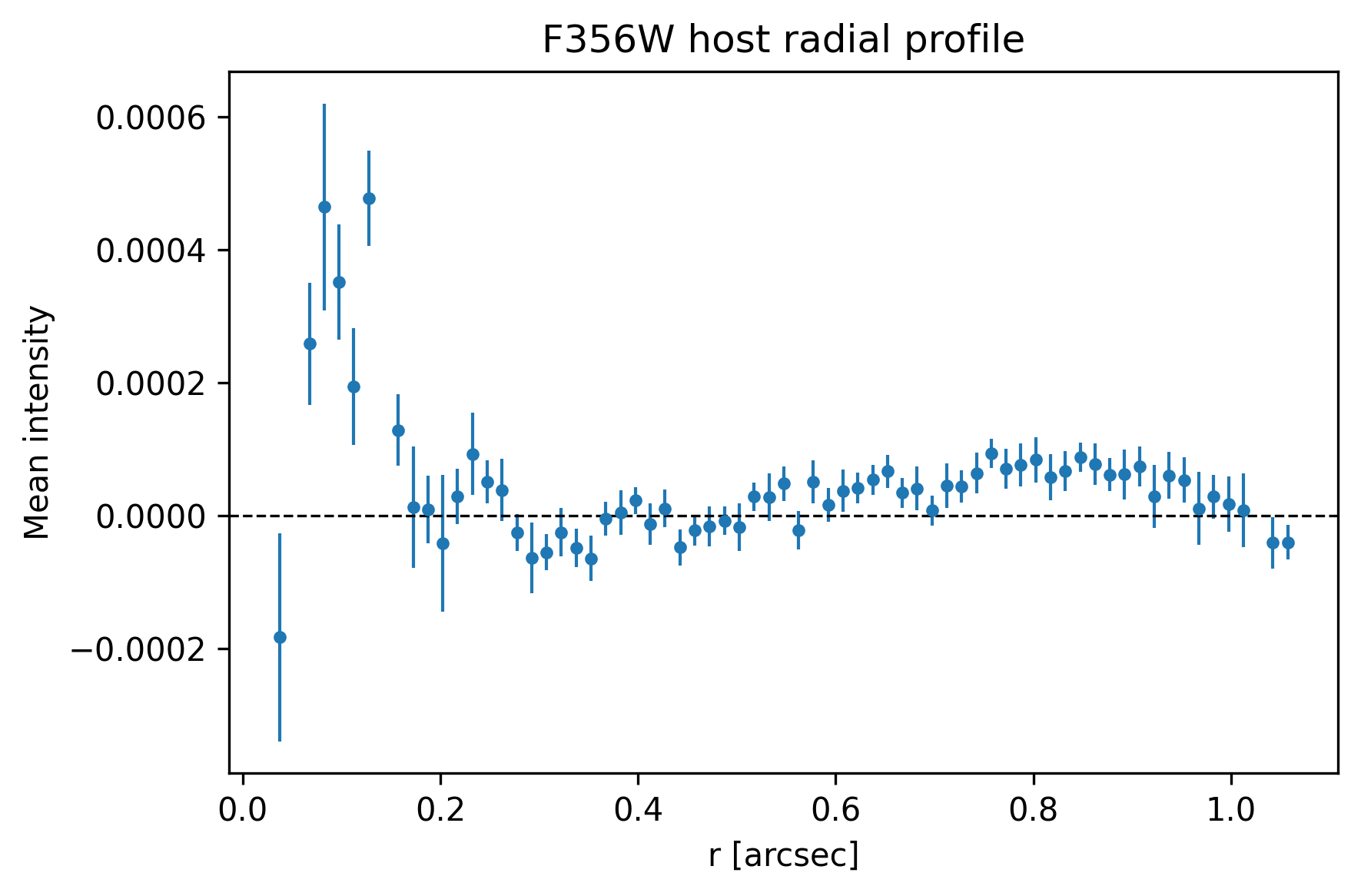}
        \small (e) F356W
    \end{minipage}
    \hfill
    \begin{minipage}[t]{0.435\textwidth}
        \centering
        \includegraphics[width=\textwidth]{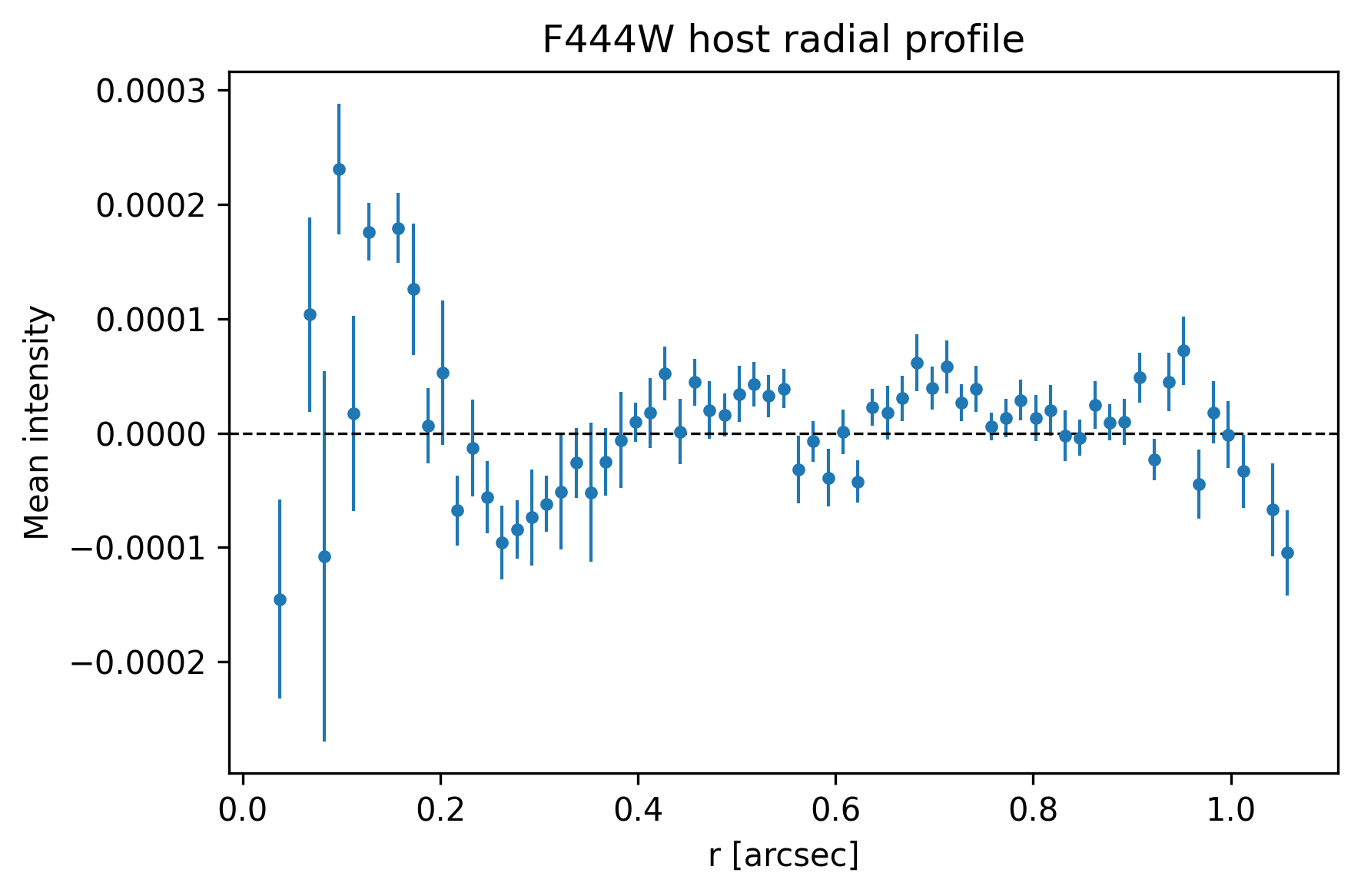}
        \small (f) F444W
    \end{minipage}
    
    \caption{Radial profiles of the stacked residual emission obtained after subtraction of the best-fit point-source model in the six NIRCam bands. Significant positive non-central residual emission is detected in all six bands, concentrated primarily within the inner $\sim0.15^{\prime\prime}$.}
    
    \label{fig:profile}
\end{figure}

\clearpage
\section{Consistency checks with PSFEx models}
\label{sec:appendix_psfex}

\begin{figure*}[t]
    \centering
    \includegraphics[width=0.75\textwidth]{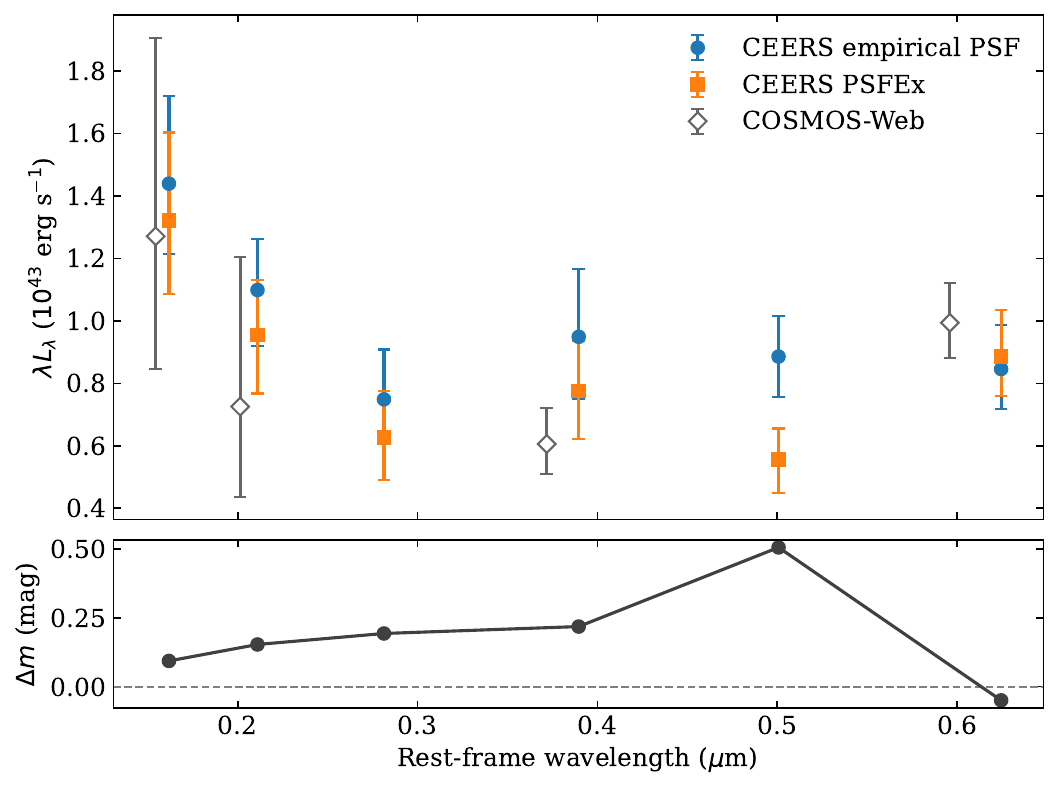}
    \caption{Comparison of the rest-frame extended-component photometry of CEERS and COSMOS-Web LRDs. In the upper panel, blue circles and orange squares represent the stacked measurements obtained using empirical stellar PSFs and locally constructed PSFEx models, respectively. The error bars represent bootstrap uncertainties. Gray open diamonds show the published COSMOS-Web measurements of \citet{Zhang2026LRDHost}. The rest-frame wavelengths and monochromatic luminosities are calculated at $z=6.11$ for CEERS and $z=6.45$ for COSMOS-Web. The lower panel shows the magnitude differences between the two CEERS PSF approaches, defined as $\Delta m=m_{\rm PSFEx}-m_{\rm empirical}$. The largest difference occurs in F356W.}
    \label{fig:psfex_photometry}
\end{figure*}

\begin{figure*}[t]
    \centering
    \includegraphics[width=0.95\textwidth]{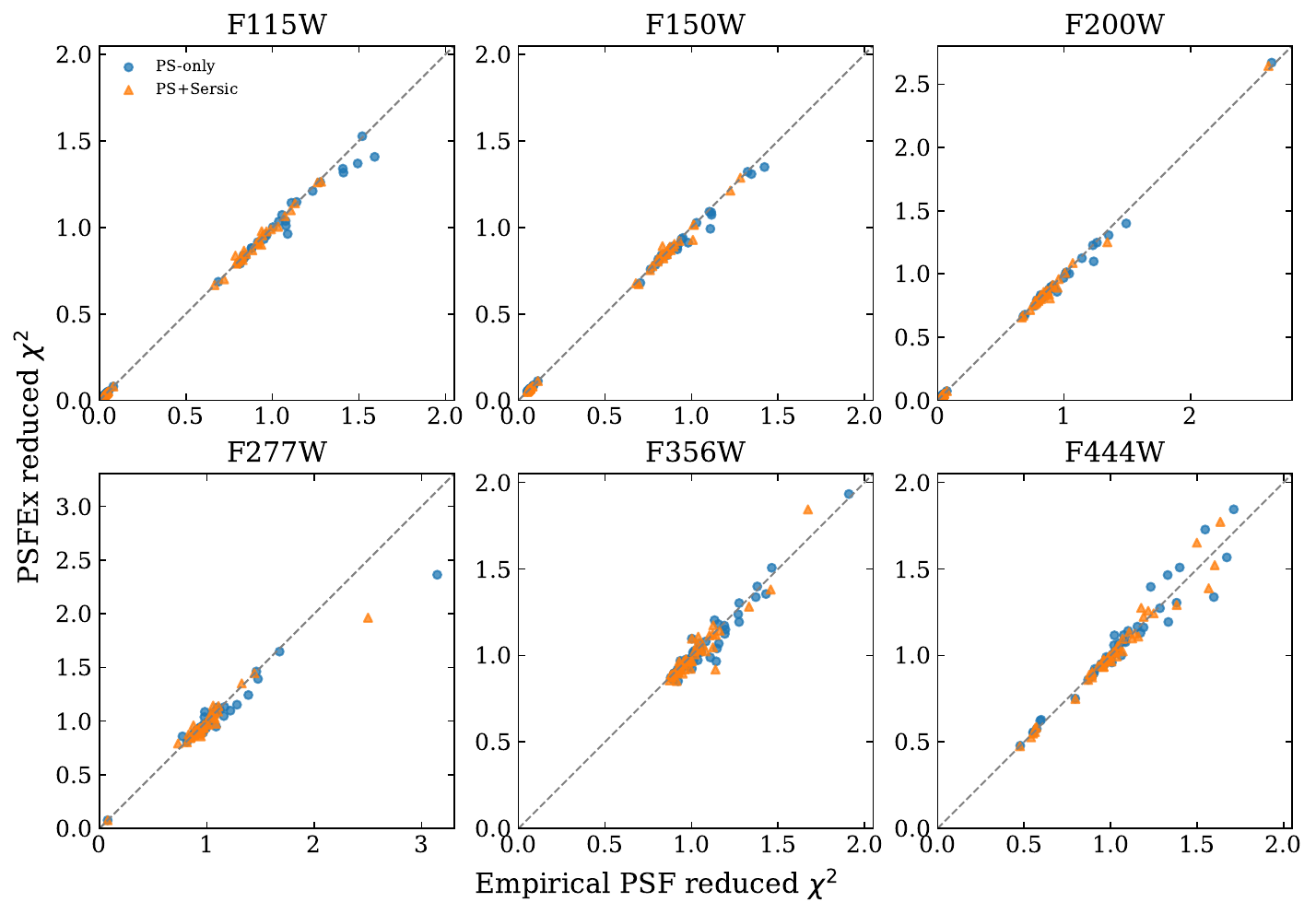}
    \caption{Comparison of individual-object reduced $\chi^2$ values obtained using empirical stellar PSFs and locally constructed PSFEx models in the six NIRCam bands. Blue circles and orange triangles represent the PS-only and PS+S\'ersic fits, respectively. Each point represents paired measurements of the same LRD using the two PSF approaches. The dashed lines indicate the one-to-one relation. Both PSF approaches yield similar fitting quality across the six bands.}
    \label{fig:psfex_chisq}
\end{figure*}

We compare the fiducial empirical stellar PSF results with those obtained using locally constructed PSFEx models. Table~\ref{tab:psfex_stack} summarizes the stacked PS+S\'ersic measurements from the PSFEx analysis. Figure~\ref{fig:psfex_photometry} compares the directly measured extended-component photometry from both CEERS PSF approaches with the published COSMOS-Web measurements of \citet{Zhang2026LRDHost} in the four overlapping NIRCam bands. Figure~\ref{fig:psfex_chisq} presents the individual fitting quality for the two CEERS PSF approaches.

\begingroup
\renewcommand{\arraystretch}{1.45}
\begin{deluxetable*}{lccccc}
\tabletypesize{\small}
\tablewidth{\textwidth}
\tablecaption{Summary of the stacked extended-component measurements and mean individual extended-to-total flux ratios obtained using PSFEx models in the six NIRCam bands. The uncertainties of the stacked parameters are estimated from the 16th--84th percentile intervals of 300 bootstrap realizations, while those of the mean individual extended-to-total flux ratios are estimated from 3000 bootstrap realizations. The axis ratios are reported as bootstrap medians.\label{tab:psfex_stack}}
\tablehead{
\colhead{Filter}
& \colhead{Extended-component magnitude}
& \colhead{$n$}
& \colhead{$R_{\rm e}$ (kpc)}
& \colhead{$q$}
& \colhead{Mean individual E/T}
}
\startdata
F115W
& $\mathstrut 28.73^{+0.21}_{-0.21}$
& $\mathstrut 0.84^{+0.26}_{-0.20}$
& $\mathstrut 0.28^{+0.02}_{-0.03}$
& $\mathstrut 0.77^{+0.10}_{-0.10}$
& $\mathstrut 0.51^{+0.05}_{-0.05}$ \\[3pt]
F150W
& $\mathstrut 28.80^{+0.24}_{-0.18}$
& $\mathstrut 0.98^{+0.25}_{-0.21}$
& $\mathstrut 0.25^{+0.02}_{-0.02}$
& $\mathstrut 0.80^{+0.08}_{-0.11}$
& $\mathstrut 0.48^{+0.04}_{-0.04}$ \\[3pt]
F200W
& $\mathstrut 28.94^{+0.26}_{-0.23}$
& $\mathstrut 1.02^{+0.25}_{-0.20}$
& $\mathstrut 0.24^{+0.03}_{-0.02}$
& $\mathstrut 0.77^{+0.11}_{-0.12}$
& $\mathstrut 0.42^{+0.05}_{-0.05}$ \\[3pt]
F277W
& $\mathstrut 28.35^{+0.24}_{-0.21}$
& $\mathstrut 1.31^{+0.30}_{-0.40}$
& $\mathstrut 0.28^{+0.05}_{-0.05}$
& $\mathstrut 0.68^{+0.14}_{-0.12}$
& $\mathstrut 0.37^{+0.04}_{-0.04}$ \\[3pt]
F356W
& $\mathstrut 28.45^{+0.23}_{-0.18}$
& $\mathstrut 1.54^{+0.89}_{-0.92}$
& $\mathstrut 0.23^{+0.05}_{-0.06}$
& $\mathstrut 0.57^{+0.18}_{-0.07}$
& $\mathstrut 0.23^{+0.03}_{-0.03}$ \\[3pt]
F444W
& $\mathstrut 27.70^{+0.17}_{-0.17}$
& $\mathstrut 0.73^{+0.79}_{-0.02}$
& $\mathstrut 0.17^{+0.01}_{-0.00}$
& $\mathstrut 0.61^{+0.15}_{-0.11}$
& $\mathstrut 0.26^{+0.03}_{-0.03}$ \\
\enddata
\end{deluxetable*}
\endgroup

\clearpage
\onecolumngrid

\section{Individual E/T ratios as a function of color}
\label{app:et_color}

\begin{figure}[t]
    \centering
    \includegraphics[width=0.90\textwidth]{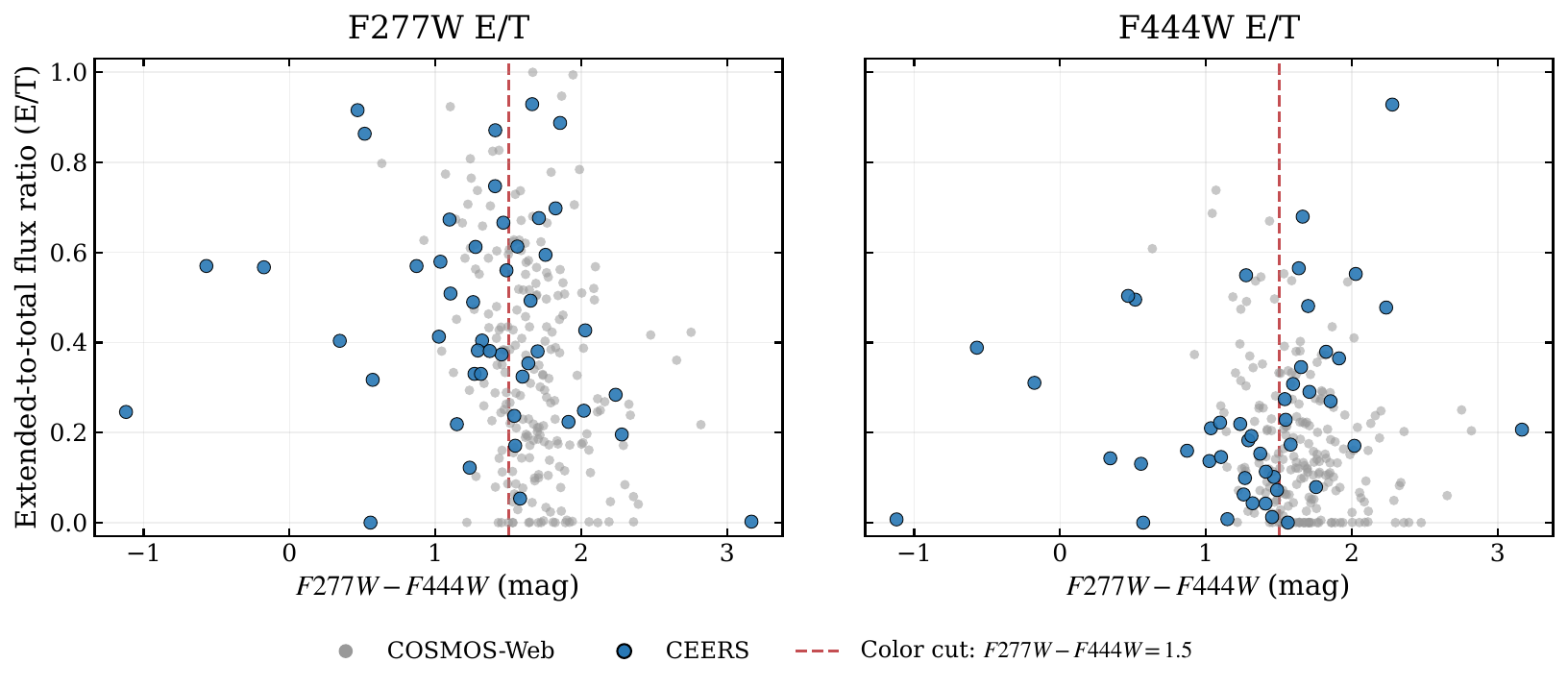}
    \caption{Individual extended-to-total flux ratios (E/T) as a function of observed $F277W-F444W$ color for the CEERS and COSMOS-Web samples. The left and right panels show the E/T ratios in F277W and F444W, respectively. Blue and gray points represent the 46 CEERS LRDs and 216 COSMOS-Web LRDs, respectively. The vertical dashed line marks the $F277W-F444W=1.5$ mag reference threshold. COSMOS-Web source ID 381683 is excluded from both panels because its F277W decomposition yields an unphysical E/T ratio greater than unity.}
    \label{fig:et_color}
\end{figure}

We further compare the individual extended-to-total flux ratios with the observed $F277W-F444W$ color for the CEERS and COSMOS-Web samples (Figure~\ref{fig:et_color}). The two panels show the E/T ratios measured in F277W and F444W, respectively, with the $F277W-F444W=1.5$ mag reference threshold indicated by the vertical dashed line.

\clearpage
\section{Catalog of the Final LRD Sample}
\label{app:catalog}
\begin{deluxetable*}{rccccccccc}
\tabletypesize{\scriptsize}
\tablewidth{0pt}
\tablecaption{Catalog of the 46 LRDs in the Final Sample\label{tab:lrd_catalog}}
\tablehead{
\colhead{ID} & \colhead{R.A.} & \colhead{Decl.} & \colhead{$z_{\rm spec}$} & \colhead{$z_{\rm phot}$} & \colhead{Broad Balmer} & \colhead{F444W} & \colhead{F115W$-$F150W} & \colhead{F277W$-$F444W} & \colhead{Pointing} \\
\colhead{} & \colhead{(deg)} & \colhead{(deg)} & \colhead{} & \colhead{} & \colhead{} & \colhead{(AB mag)} & \colhead{(mag)} & \colhead{(mag)} & \colhead{}
}
\startdata
260 & 214.8057680 & 52.8780480 & 5.6229 & 7.93 & H$\alpha$ & 26.19 & -0.21 & 1.32 & 3 \\
672 & 214.8896770 & 52.8329770 & 5.6660 &  & H$\alpha$ & 27.07 & -0.09 & 1.03 & 6 \\
1507 & 214.9372049 & 52.9653511 &  & 9.01 &  & 27.08 & 0.27 & 1.70 & 1 \\
1604 & 214.9022374 & 52.9393697 &  & 8.62 &  & 26.50 & 1.05 & 1.71 & 2 \\
1669 & 214.8176970 & 52.8778550 & 5.4457 & 5.47 & H$\alpha$ & 25.61 & -0.13 & 1.02 & 3 \\
1914 & 214.9984080 & 53.0046190 &  & 6.49 &  & 24.93 & -0.18 & 2.24 & 1 \\
1954 & 215.0028420 & 53.0075880 &  & 7.48 &  & 26.35 & 0.30 & 1.45 & 1 \\
2782 & 214.8234530 & 52.8302810 & 5.2400 &  & H$\alpha$ & 24.91 & 0.01 & 0.34 & 6 \\
2821 & 214.9568340 & 52.9731536 &  & 5.86 &  & 25.87 & -0.14 & 1.64 & 1 \\
3184 & 214.8864225 & 52.8233786 &  & 6.55 &  & 27.11 & 0.34 & 1.41 & 9 \\
3729 & 214.9257607 & 52.9456616 & 5.0885 & 5.26 & H$\alpha$ & 25.99 & -0.03 & 1.55 & 2 \\
4363 & 214.7803700 & 52.8348020 &  & 4.75 &  & 26.72 & -0.63 & 0.56 & 3 \\
4552 & 214.8967641 & 52.8757973 & 6.1365 & 6.10 & H$\alpha$ & 27.21 & 0.31 & 1.28 & 5 \\
4742 & 215.1314689 & 52.9849141 &  & 7.48 &  & 26.44 & -0.27 & 3.17 & 7 \\
5291 & 214.8760316 & 52.8061093 & 5.7958 & 5.77 & H$\alpha$ & 25.40 & -0.12 & 1.75 & 9 \\
5760 & 214.9724450 & 52.9621960 & 5.0795 &  & H$\alpha$ & 25.90 & 0.18 & 1.23 & 1 \\
5787 & 215.0617802 & 52.9311768 &  & 7.39 &  & 26.91 & -0.22 & 1.91 & 7 \\
5797 & 215.1437160 & 52.9888945 &  & 8.32 &  & 27.36 & 0.46 & 1.65 & 7 \\
5815 & 214.9755310 & 52.9252670 & 5.1100 &  & H$\alpha$ & 26.45 & 0.07 & 1.10 & 5 \\
6126 & 214.9233800 & 52.9255900 & 5.2870 &  & H$\alpha$ & 25.05 & 0.43 & 1.27 & 2 \\
6335 & 214.9272433 & 52.9338926 &  & 5.89 &  & 24.80 & -0.13 & 1.56 & 2 \\
6411 & 215.1091850 & 52.9397700 & 4.8800 &  & H$\alpha$ & 27.14 & -0.13 & -0.57 & 7 \\
6746 & 214.9909830 & 52.9165210 & 5.6800 &  & H$\alpha$ & 25.17 & 0.10 & 1.58 & 5 \\
7902 & 214.8868000 & 52.8553800 & 4.9500 &  & H$\alpha$ & 24.69 & 0.63 & 1.29 & 6 \\
9370 & 214.9102805 & 52.8600731 &  & 7.21 &  & 25.83 & -0.77 & 1.66 & 5 \\
9410 & 215.0084900 & 52.9779710 &  & 6.40 &  & 25.51 & -0.05 & 1.60 & 1 \\
9524 & 214.8066661 & 52.8378071 &  & 6.49 &  & 25.31 & 0.08 & 1.47 & 3 \\
9665 & 214.8998043 & 52.8015414 &  & 5.17 &  & 26.49 & 0.36 & 1.37 & 9 \\
10403 & 215.1072079 & 52.9428524 &  & 6.34 &  & 27.33 & -0.45 & 1.41 & 7 \\
11184 & 214.8924750 & 52.8568920 & 6.7300 & 7.32 & H$\beta$ & 25.64 & 0.13 & 1.10 & 6 \\
12002 & 214.8964700 & 52.7876884 &  & 7.30 &  & 25.46 & 0.73 & 2.02 & 9 \\
12337 & 215.1370160 & 52.9556504 &  & 6.52 &  & 26.29 & -0.45 & 2.28 & 7 \\
13050 & 214.8091550 & 52.8684810 & 5.6230 & 8.14 & H$\alpha$ & 25.96 & 0.02 & 2.03 & 3 \\
13272 & 215.0817101 & 52.9122515 &  & 5.68 &  & 26.61 & 0.21 & 1.82 & 7 \\
14924 & 214.8761500 & 52.8808330 & 8.3500 & 8.95 & H$\beta$ & 25.74 & 0.70 & 1.49 & 2 \\
17301 & 214.9874850 & 52.8731150 & 5.2260 &  & H$\alpha$ & 25.96 & 0.06 & 0.52 & 8 \\
20496 & 215.0782570 & 52.9485040 & 6.7800 &  & H$\beta$ & 26.27 & -0.11 & 1.31 & 7 \\
23173 & 215.0371950 & 52.9067110 &  & 7.39 &  & 25.55 & 0.02 & 0.87 & 8 \\
29489 & 215.0220710 & 52.9207860 & 4.5400 &  & H$\alpha$ & 25.91 & 0.03 & 0.57 & 8 \\
37032 & 214.8493880 & 52.8118240 & 3.8500 &  & H$\alpha$ & 25.48 & 0.45 & 1.15 & 6 \\
42803 & 214.9295240 & 52.8879190 & 7.1500 &  & H$\beta$ & 26.14 & 0.18 & 1.85 & 5 \\
45599 & 214.8311030 & 52.8241240 & 4.8620 &  & H$\alpha$ & 27.27 & -0.11 & -1.12 & 6 \\
46985 & 214.8056540 & 52.8094970 & 4.9630 &  & H$\alpha$ & 25.70 & 0.01 & -0.18 & 6 \\
50812 & 214.8454870 & 52.8482810 & 3.5190 &  & H$\alpha$ & 25.62 & -0.02 & 0.47 & 6 \\
926125 & 215.1370810 & 52.9885540 & 5.2840 &  & H$\alpha$ & 25.36 & -0.20 & 1.54 & 7 \\
932920 & 214.9278190 & 52.8500010 & 7.4800 &  & Uncertain & 26.67 & 0.03 & 1.26 & 9
\enddata
\tablecomments{Coordinates are in J2000. F444W magnitudes and colors are derived from the total magnitudes of the individual point-source$+$S\'ersic fits. Spectroscopic redshifts are adopted where available. Blank entries indicate unavailable redshifts or no confirmed broad Balmer emission in our literature cross-match.}
\end{deluxetable*}

\clearpage
\bibliographystyle{aasjournalv7.1}
\bibliography{references}

\begin{thebibliography}{}
\expandafter\ifx\csname natexlab\endcsname\relax\def\natexlab#1{#1}\fi
\providecommand{\url}[1]{\href{#1}{#1}}
\providecommand{\dodoi}[1]{doi:~\href{http://doi.org/#1}{\nolinkurl{#1}}}
\providecommand{\doeprint}[1]{\href{http://ascl.net/#1}{\nolinkurl{http://ascl.net/#1}}}
\providecommand{\doarXiv}[1]{\href{https://arxiv.org/abs/#1}{\nolinkurl{https://arxiv.org/abs/#1}}}

\bibitem[{H.~B. Akins {et~al.}(2025)Akins, Casey, Lambrides, Allen, Andika,
  Brinch, Champagne, Cooper, Ding, Drakos, Faisst, Finkelstein, Franco,
  Fujimoto, Gentile, Gillman, Gozaliasl, Harish, Hayward, Hirschmann, Ilbert,
  Kartaltepe, Kocevski, Koekemoer, Kokorev, Liu, Long, McCracken, McKinney,
  Onoue, Paquereau, Renzini, Rhodes, Robertson, Shuntov, Silverman, Tanaka,
  Toft, Trakhtenbrot, Valentino, \& Zavala}]{Akins2025}
Akins, H.~B., Casey, C.~M., Lambrides, E., {et~al.} 2025,
  \bibinfo{title}{{COSMOS-Web}: The Overabundance and Physical Nature of
  ``Little Red Dots''---Implications for Early Galaxy and {SMBH} Assembly,} The
  Astrophysical Journal, 991, 37, \dodoi{10.3847/1538-4357/ade984}

\bibitem[{M.~B. Bagley {et~al.}(2023)Bagley, Finkelstein, Koekemoer, Ferguson,
  Arrabal~Haro, Dickinson, {et~al.}}]{Bagley2023CEERS}
Bagley, M.~B., Finkelstein, S.~L., Koekemoer, A.~M., {et~al.} 2023,
  \bibinfo{title}{{CEERS Epoch 1 NIRCam Imaging: Reduction Methods and
  Simulations Enabling Early JWST Science Results},} ApJL, 946, L12,
  \dodoi{10.3847/2041-8213/acbb08}

\bibitem[{G. Barro {et~al.}(2024)Barro, P{\'e}rez-Gonz{\'a}lez, Kocevski,
  McGrath, Trump, Simons, Somerville, Yung, Arrabal~Haro, Akins,
  {et~al.}}]{Barro2024}
Barro, G., P{\'e}rez-Gonz{\'a}lez, P.~G., Kocevski, D.~D., {et~al.} 2024,
  \bibinfo{title}{Extremely Red Galaxies at $z = 5$--9 with {MIRI} and
  {NIRSpec}: Dusty Galaxies or Obscured Active Galactic Nuclei?} The
  Astrophysical Journal, 963, 128, \dodoi{10.3847/1538-4357/ad167e}

\bibitem[{S.
  {Bonaque-Gonz{\'a}lez}(2026){Bonaque-Gonz{\'a}lez}}]{BonaqueGonzalez2026}
{Bonaque-Gonz{\'a}lez}, S. 2026, \bibinfo{title}{Broad-band host measurements
  of little red dots and similar compact nuclei require source-conditioned
  polychromatic PSFs,} arXiv e-prints, \dodoi{10.48550/arXiv.2608.30459}

\bibitem[{M. Brooks {et~al.}(2025)Brooks, Simons, Trump, Taylor, Backhaus,
  Davis, Buat, Cleri, Finkelstein, Hirschmann, {et~al.}}]{Brooks2024}
Brooks, M., Simons, R.~C., Trump, J.~R., {et~al.} 2025, \bibinfo{title}{Here
  There Be (Dusty) Monsters: High-redshift Active Galactic Nuclei Are Dustier
  than Their Hosts,} The Astrophysical Journal, 986, 177,
  \dodoi{10.3847/1538-4357/addac4}

\bibitem[{G. {Bruzual} {\&} S. {Charlot}(2003){Bruzual} \&
  {Charlot}}]{BruzualCharlot2003}
{Bruzual}, G., \& {Charlot}, S. 2003, \bibinfo{title}{Stellar population
  synthesis at the resolution of 2003,} MNRAS, 344, 1000,
  \dodoi{10.1046/j.1365-8711.2003.06897.x}

\bibitem[{D. {Calzetti} {et~al.}(2000){Calzetti}, {Armus}, {Bohlin}, {Kinney},
  {Koornneef}, \& {Storchi-Bergmann}}]{Calzetti2000}
{Calzetti}, D., {Armus}, L., {Bohlin}, R.~C., {et~al.} 2000,
  \bibinfo{title}{The Dust Content and Opacity of Actively Star-forming
  Galaxies,} ApJ, 533, 682, \dodoi{10.1086/308692}

\bibitem[{A.~C. Carnall {et~al.}(2018)Carnall, McLure, Dunlop, \&
  Dav{\'e}}]{Carnall2018}
Carnall, A.~C., McLure, R.~J., Dunlop, J.~S., \& Dav{\'e}, R. 2018,
  \bibinfo{title}{Inferring the star formation histories of massive quiescent
  galaxies with {BAGPIPES}: Evidence for multiple quenching mechanisms,}
  Monthly Notices of the Royal Astronomical Society, 480, 4379,
  \dodoi{10.1093/mnras/sty2169}

\bibitem[{M. Chatzikos {et~al.}(2023)Chatzikos, Bianchi, Camilloni,
  {et~al.}}]{Chatzikos2023Cloudy}
Chatzikos, M., Bianchi, S., Camilloni, F., {et~al.} 2023, \bibinfo{title}{The
  2023 Release of {Cloudy},} Revista Mexicana de Astronom{\'i}a y
  Astrof{\'i}sica, 59, 327, \dodoi{10.22201/ia.01851101p.2023.59.02.12}

\bibitem[{C.-H. {Chen} {et~al.}(2025){Chen}, {Ho}, {Li}, \&
  {Inayoshi}}]{Chen2025Nebular}
{Chen}, C.-H., {Ho}, L.~C., {Li}, R., \& {Inayoshi}, K. 2025,
  \bibinfo{title}{The Physical Nature of the Off-center Extended Emission
  Associated with the Little Red Dots,} The Astrophysical Journal Letters, 989,
  L12, \dodoi{10.3847/2041-8213/adee0a}

\bibitem[{A.~P. {Cloonan} {et~al.}(2026){Cloonan}, {Whitaker}, {Manning},
  {Williams}, {Greene}, {Oesch}, {Weibel}, {Brammer}, {de Graaff}, {Hviding},
  {Dayal}, {Jespersen}, {Ji}, {Labbe}, {Xiao}, \& {Zhang}}]{Cloonan2026}
{Cloonan}, A.~P., {Whitaker}, K.~E., {Manning}, S.~M., {et~al.} 2026,
  \bibinfo{title}{A {PANORAMIC} of {UV}-optical Morphologies of ``Little Red
  Dots'': Two Groups of {LRDs} Distinguished by {UV} Half-light Radius,} arXiv
  e-prints, arXiv:2603.24700.
\newblock \doarXiv{2603.24700}

\bibitem[{X. Ding {et~al.}(2020)Ding, Silverman, Treu, Schulze, Schramm,
  Birrer, Park, Jahnke, Bennert, Kartaltepe, Koekemoer, Malkan, \&
  Sanders}]{Ding2020}
Ding, X., Silverman, J., Treu, T., {et~al.} 2020, \bibinfo{title}{The Mass
  Relations between Supermassive Black Holes and Their Host Galaxies at $1 < z
  < 2$ with {HST}/{WFC3},} The Astrophysical Journal, 888, 37,
  \dodoi{10.3847/1538-4357/ab5b90}

\bibitem[{B. Efron(1979)Efron}]{Efron1979}
Efron, B. 1979, \bibinfo{title}{{Bootstrap Methods: Another Look at the
  Jackknife},} The Annals of Statistics, 7, 1, \dodoi{10.1214/aos/1176344552}

\bibitem[{S.~L. Finkelstein {et~al.}(2025)Finkelstein, Bagley, Arrabal~Haro,
  Dickinson, Ferguson, Kartaltepe, {et~al.}}]{Finkelstein2025CEERS}
Finkelstein, S.~L., Bagley, M.~B., Arrabal~Haro, P., {et~al.} 2025,
  \bibinfo{title}{{The Cosmic Evolution Early Release Science Survey (CEERS)},}
  The Astrophysical Journal Letters, 983, L4, \dodoi{10.3847/2041-8213/adbbd3}

\bibitem[{{}{Gaia Collaboration} {et~al.}(2023){Gaia Collaboration}, Vallenari,
  Brown, Prusti, de~Bruijne, {et~al.}}]{Gaia2023DR3}
{Gaia Collaboration}, Vallenari, A., Brown, A. G.~A., {et~al.} 2023,
  \bibinfo{title}{{Gaia Data Release 3. Summary of the content and survey
  properties},} \aap, 674, A1, \dodoi{10.1051/0004-6361/202243940}

\bibitem[{J.~E. Greene {et~al.}(2024)Greene, Labb{\'e}, Goulding, Furtak,
  Chemerynska, Kokorev, {et~al.}}]{Greene2024}
Greene, J.~E., Labb{\'e}, I., Goulding, A.~D., {et~al.} 2024,
  \bibinfo{title}{{UNCOVER} Spectroscopy Confirms the Surprising Ubiquity of
  Active Galactic Nuclei in Red Sources at $z > 5$,} The Astrophysical Journal,
  964, 39, \dodoi{10.3847/1538-4357/ad1e5f}

\bibitem[{C.~M. Gunasekera {et~al.}(2023)Gunasekera, van Hoof, Chatzikos, \&
  Ferland}]{Gunasekera2023Cloudy}
Gunasekera, C.~M., van Hoof, P. A.~M., Chatzikos, M., \& Ferland, G.~J. 2023,
  \bibinfo{title}{The 23.01 Release of {Cloudy},} Research Notes of the
  American Astronomical Society, 7, 246, \dodoi{10.3847/2515-5172/ad0e75}

\bibitem[{B.~W. Holwerda {et~al.}(2024)Holwerda, Hsu, Hathi, Bisigello, de~la
  Vega, {et~al.}}]{Holwerda2024}
Holwerda, B.~W., Hsu, C.-C., Hathi, N., {et~al.} 2024, \bibinfo{title}{{Cosmic
  evolution early release science survey (CEERS): multiclassing galactic dwarf
  stars in the deep JWST/NIRCam},} \mnras, 529, 1067,
  \dodoi{10.1093/mnras/stae316}

\bibitem[{Y. {Ishikawa} {et~al.}(2026){Ishikawa}, {Eilers}, {Naidu}, {Matthee},
  {Bordoloi}, {Chisholm}, {Greene}, {Ma}, {Oesch}, {Sun}, {Torralba}, {Weaver},
  {Wuyts}, \& {Xiao}}]{Ishikawa2026}
{Ishikawa}, Y., {Eilers}, A.-C., {Naidu}, R.~P., {et~al.} 2026,
  \bibinfo{title}{Spatial Decomposition of Little Red Dots with {JWST/NIRSpec
  IFU} into Broad-line Red Cores and Narrow-line Blue Host Galaxies,} arXiv
  e-prints, arXiv:2607.09647.
\newblock \doarXiv{2607.09647}

\bibitem[{Z. {Ji} {et~al.}(2026{\natexlab{a}}){Ji}, {Sun}, {Giavalisco}, {de
  Graaff}, {Williams}, {Zhu}, {Rieke}, \& {Rieke}}]{Ji2026}
{Ji}, Z., {Sun}, Y., {Giavalisco}, M., {et~al.} 2026{\natexlab{a}},
  \bibinfo{title}{Through the Veil: Ly$\alpha$ Illuminates the Host Galaxies of
  Little Red Dots,} arXiv e-prints, arXiv:2606.09970.
\newblock \doarXiv{2606.09970}

\bibitem[{M. Killi {et~al.}(2024)Killi, Watson, Brammer, McPartland,
  Antwi-Danso, Newshore, Coe, Allen, Fynbo, Gould, Heintz, Rusakov, \&
  Vejlgaard}]{Killi2024}
Killi, M., Watson, D., Brammer, G., {et~al.} 2024, \bibinfo{title}{Deciphering
  the {JWST} spectrum of a little red dot at $z \sim 4.53$: An obscured {AGN}
  and its star-forming host,} Astronomy \& Astrophysics, 691, A52,
  \dodoi{10.1051/0004-6361/202348857}

\bibitem[{D.~D. Kocevski {et~al.}(2023)Kocevski, Onoue, Inayoshi, Trump,
  Arrabal~Haro, Grazian, Dickinson, Finkelstein, Kartaltepe, Hirschmann,
  {et~al.}}]{Kocevski2023}
Kocevski, D.~D., Onoue, M., Inayoshi, K., {et~al.} 2023, \bibinfo{title}{Hidden
  Little Monsters: Spectroscopic Identification of Low-mass, Broad-line {AGN}s
  at $z > 5$ with {CEERS},} The Astrophysical Journal Letters, 954, L4,
  \dodoi{10.3847/2041-8213/ace5a0}

\bibitem[{D.~D. Kocevski {et~al.}(2025)Kocevski, Finkelstein, Barro, Taylor,
  Calabr{\`o}, Laloux, Buchner, Trump, Leung, Yang, {et~al.}}]{Kocevski2025}
Kocevski, D.~D., Finkelstein, S.~L., Barro, G., {et~al.} 2025,
  \bibinfo{title}{The Rise of Faint, Red Active Galactic Nuclei at $z > 4$: A
  Sample of Little Red Dots in the {JWST} Extragalactic Legacy Fields,} The
  Astrophysical Journal, 986, 126, \dodoi{10.3847/1538-4357/adbc7d}

\bibitem[{M. Kokubo {\&} Y. Harikane(2025)Kokubo \&
  Harikane}]{KokuboHarikane2025}
Kokubo, M., \& Harikane, Y. 2025, \bibinfo{title}{Challenging the Active
  Galactic Nucleus Scenario for {JWST/NIRSpec} Little Red Dot and Non--Little
  Red Dot Broad {H}$\alpha$ Emitters in Light of Nondetection of {NIRCam}
  Photometric Variability and X-Ray,} \apj, 995, 24,
  \dodoi{10.3847/1538-4357/ae119e}

\bibitem[{P. {Kroupa} {\&} C.~M. {Boily}(2002){Kroupa} \&
  {Boily}}]{KroupaBoily2002}
{Kroupa}, P., \& {Boily}, C.~M. 2002, \bibinfo{title}{On the mass function of
  star clusters,} MNRAS, 336, 1188, \dodoi{10.1046/j.1365-8711.2002.05848.x}

\bibitem[{J.~J. Matthee {et~al.}(2024)Matthee, Naidu, Brammer, Chisholm,
  Eilers, Goulding, Greene, Kashino, Labb{\'e}, Lilly, {et~al.}}]{Matthee2024}
Matthee, J.~J., Naidu, R.~P., Brammer, G., {et~al.} 2024,
  \bibinfo{title}{Little Red Dots: An Abundant Population of Faint Active
  Galactic Nuclei at $z \sim 5$ Revealed by the {EIGER} and {FRESCO} {JWST}
  Surveys,} The Astrophysical Journal, 963, 129,
  \dodoi{10.3847/1538-4357/ad2345}

\bibitem[{R.~P. Naidu {et~al.}(2026)Naidu, Matthee, Katz, de~Graaff, Oesch,
  {et~al.}}]{Naidu2026BHStar}
Naidu, R.~P., Matthee, J., Katz, H., {et~al.} 2026, \bibinfo{title}{A
  gas-enshrouded and gas-reddened black hole at cosmic dawn,} Nature, 656, 329,
  \dodoi{10.1038/s41586-026-10846-4}

\bibitem[{P.~G. P{\'e}rez-Gonz{\'a}lez {et~al.}(2024)P{\'e}rez-Gonz{\'a}lez,
  Barro, Rieke, Lyu, Rieke, Alberts, {et~al.}}]{PerezGonzalez2024}
P{\'e}rez-Gonz{\'a}lez, P.~G., Barro, G., Rieke, G.~H., {et~al.} 2024,
  \bibinfo{title}{What Is the Nature of Little Red Dots and what Is Not, {MIRI
  SMILES} Edition,} The Astrophysical Journal, 968, 4,
  \dodoi{10.3847/1538-4357/ad38bb}

\bibitem[{P.~G. {P{\'e}rez-Gonz{\'a}lez}
  {et~al.}(2026){P{\'e}rez-Gonz{\'a}lez}, {Barro}, {Carniani}, {D'Eugenio},
  {Rieke}, {Tripodi}, {Bunker}, {Ji}, {Marques-Chaves}, {Schaerer}, {Venturi},
  {Ar{\'e}valo-Gonz{\'a}lez}, {Arribas}, {Rinaldi}, {Rodr{\'i}guez Del Pino},
  {Witstok}, {et~al.}}]{PerezGonzalez2026}
{P{\'e}rez-Gonz{\'a}lez}, P.~G., {Barro}, G., {Carniani}, S., {et~al.} 2026,
  \bibinfo{title}{Little Red Dots: One Photometric Tag Concealing Diverse
  Spectroscopic Flavors of Massive Star Formation and Black Hole Activity,}
  arXiv e-prints, arXiv:2602.20247.
\newblock \doarXiv{2602.20247}

\bibitem[{{}{Planck Collaboration} {et~al.}(2020){Planck Collaboration},
  Aghanim, Akrami, Ashdown, Aumont, Baccigalupi, {et~al.}}]{Planck2020}
{Planck Collaboration}, Aghanim, N., Akrami, Y., {et~al.} 2020,
  \bibinfo{title}{{Planck 2018 Results. VI. Cosmological Parameters},} A\&A,
  641, A6, \dodoi{10.1051/0004-6361/201833910}

\bibitem[{V. Rusakov {et~al.}(2026)Rusakov, Watson, Nikopoulos, Brammer,
  Gottumukkala, Harvey, Heintz, Damgaard, Sim, Sneppen, Vijayan, Adams, Austin,
  Conselice, Goolsby, Toft, \& Witstok}]{Rusakov2026}
Rusakov, V., Watson, D., Nikopoulos, G.~P., {et~al.} 2026,
  \bibinfo{title}{Little Red Dots as Young Supermassive Black Holes in Dense
  Ionized Cocoons,} Nature, 649, 574, \dodoi{10.1038/s41586-025-09900-4}

\bibitem[{D.~J. Setton {et~al.}(2025)Setton, Greene, de~Graaff, Ma, Leja,
  Matthee, Bezanson, Boogaard, Cleri, Katz, Labb{\'e}, Maseda, McConachie,
  Miller, Price, Suess, van Dokkum, Wang, Weibel, Whitaker, \&
  Williams}]{Setton2025}
Setton, D.~J., Greene, J.~E., de~Graaff, A., {et~al.} 2025,
  \bibinfo{title}{Little Red Dots at an Inflection Point: Ubiquitous {V}-shaped
  Turnover Consistently Occurs at the Balmer Limit,} ApJ, 995, 118,
  \dodoi{10.3847/1538-4357/ae1500}

\bibitem[{W.~Q. Sun {et~al.}(2026)Sun, Naidu, Matthee, {de Graaff}, Chisholm,
  Greene, Oesch, Torralba, Hviding, Brammer, Simcoe, Bose, Bouwens, Dayal,
  Eilers, Fei, Furtak, Gottumukkala, Goulding, Heintz, Hirschmann, Kokorev,
  Leja, Liu, Natarajan, Santarelli, Setton, Smith, Tacchella, Volonteri,
  Walter, Weibel, \& Williams}]{Sun2026BHStar}
Sun, W.~Q., Naidu, R.~P., Matthee, J., {et~al.} 2026, \bibinfo{title}{Little
  Red Dot $-$ Host Galaxy $=$ Black Hole Star: A Gas-Enshrouded Heart at the
  Center of Every Little Red Dot,} The Open Journal of Astrophysics, 9,
  \dodoi{10.33232/001c.162505}

\bibitem[{A.~J. Taylor {et~al.}(2025)Taylor, Finkelstein, Kocevski, Jeon,
  Bromm, Amor{\'\i}n, Arrabal~Haro, Backhaus, Bagley, Ba{\~n}ados,
  {et~al.}}]{Taylor2024}
Taylor, A.~J., Finkelstein, S.~L., Kocevski, D.~D., {et~al.} 2025,
  \bibinfo{title}{Broad-line {AGN}s at $3.5 < z < 6$: The Black Hole Mass
  Function and a Connection with Little Red Dots,} The Astrophysical Journal,
  986, 165, \dodoi{10.3847/1538-4357/add15b}

\bibitem[{M. Yue {et~al.}(2024)Yue, Eilers, Ananna, Panagiotou, Kara, \&
  Miyaji}]{Yue2024}
Yue, M., Eilers, A.-C., Ananna, T.~T., {et~al.} 2024, \bibinfo{title}{Stacking
  X-ray Observations of ``Little Red Dots'': Implications for Their Active
  Galactic Nucleus Properties,} The Astrophysical Journal Letters, 974, L26,
  \dodoi{10.3847/2041-8213/ad7eba}

\bibitem[{Y. Zhang {et~al.}(2026)Zhang, Ding, Yang, Lambrides, Akins, Battisti,
  Casey, Chen, Cox, Faisst, {et~al.}}]{Zhang2026LRDHost}
Zhang, Y., Ding, X., Yang, L., {et~al.} 2026, \bibinfo{title}{Extended
  components of little red dots in the rest-frame optical,} Nature Astronomy,
  10, 1387, \dodoi{10.1038/s41550-026-02945-z}

\end{thebibliography}

\end{document}